# Main Manuscript for

# High-resolution rovibrational structure of 3-ring polycyclic aromatic hydrocarbons in the long-wave mid-infrared: Acenaphthene, acenaphthylene, and fluorene

Negar Baradaran,[1] Meijun Zou,[1] Tanay Nambiar,[1,†] Alan Chang,[1] Dominik Charczun,[1,‡] Kevin F. Lee,[2] Martin E. Fermann,[2] and Marissa L. Weichman[1,*]

[1] Department of Chemistry, Princeton University, Princeton, NJ 08544, USA
[2] IMRA America Inc., 1044 Woodridge Ave., Ann Arbor, MI 48105, USA
[†] Current address: Department of Chemistry, University of California, Berkeley, CA 94720, USA, and Chemical Sciences Division, Lawrence Berkeley National Laboratory, Berkeley, CA 94720, USA
[‡] Current address: Institute of Physics, Faculty of Physics, Astronomy and Informatics, Nicolaus Copernicus University in Toruń, Grudziądzka 5, 87-100 Toruń, Poland
[*] To whom correspondence may be addressed.
**E-mail:** weichman@princeton.edu

**Author Contributions:** N.B. and M.L.W. designed research; N.B., M.Z., T.N., A.C., and D.C. performed research; N.B. and T.N. analyzed data; K.F.L. and M.E.F. contributed new reagents/analytic tools; and N.B. and M.L.W. wrote the paper.

**Competing Interest Statement:** The authors declare no competing interest.

**Classification:** Physical Sciences; Chemistry

**This PDF file includes:**

Main Text
Figures 1 to 6
Tables 1 to 4

# Abstract

We report long-wave mid-infrared absorption spectra of the 3-ring polycyclic aromatic hydrocarbons (PAHs) acenaphthene, acenaphthylene, and fluorene. We utilize the high resolution, high sensitivity, and broad spectral bandwidth of cavity-enhanced frequency comb spectroscopy (CE-FCS) to resolve the rovibrational structure of these molecules near 7 µm. We combine CE-FCS with cryogenic buffer gas cooling to alleviate the spectral congestion that can plague large molecules at room temperature. Comparison of experimental spectra with anharmonic density functional theory calculations permits assignment of all observed vibrational bands, and rovibrational simulations permit extraction of vibrational band centers and excited-state rotational constants. We close by comparing our experimental spectra with observations of aromatic infrared bands in the photodissociation region of the Orion Bar taken by the James Webb Space Telescope, which likely arise from a complex mixture of PAHs.

# Significance Statement

Polycyclic aromatic hydrocarbons (PAHs) have long been speculated to contribute to the aromatic infrared bands (AIBs), though no specific PAH has yet been assigned as a carrier of the AIBs due in part to limited laboratory reference data. Cyano-derivatives of PAHs with as many as seven rings have recently been identified in the TMC-1 interstellar molecular cloud via their rotational transitions, pointing to a large reservoir of few-ring PAHs in space. Here, we report the first rotationally resolved infrared spectra of three 3-ring PAHs, acenaphthene, acenaphthylene, and fluorene, to inform future astrochemical searches for these species and provide new benchmarks for the *ab initio* calculations that underpin current PAH spectral databases and infrared emission models.

# Main Text

## Introduction

The aromatic infrared bands (AIBs), emission features ranging from 2 to 20 µm, are seen ubiquitously across astrophysical environments including planetary nebulae, reflection nebulae, galaxies, and various regions of the diffuse interstellar medium (1). Polycyclic aromatic hydrocarbons (PAHs) are widely accepted as the species responsible for the AIBs and thought to account for as much as 20% of the interstellar carbon budget (2–6). However, no specific carrier for the AIBs has been assigned to date and, further, no individual PAH has been identified in observational data via its vibrational fingerprint (7). This situation is due in large part to the limited state of laboratory spectroscopy of known gas-phase PAHs. State-resolved spectroscopy of these large, complex molecules requires the application of laboratory methods with state-of-the-art spectral resolution and sensitivity. Here, we deploy long-wave mid-infrared (LWIR) cavity-enhanced frequency comb spectroscopy (CE-FCS) and cryogenic buffer gas cooling to resolve rovibrational structure in the 3-ring PAHs acenaphthene ($C_{12}H_{10}$), acenaphthylene ($C_{12}H_8$), and fluorene ($C_{13}H_{10}$) for the first time.

All astrochemical identifications of PAHs to date have been made via comparison of radio telescope data to laboratory microwave spectra (7, 8). PAH detections have accelerated dramatically in recent years thanks to the prolific GOTHAM (9–14) and QUIJOTE (15–19) surveys, both of which target the Taurus molecular cloud (TMC-1). Most PAHs have no permanent dipole moment or are only weakly polar and are therefore invisible to microwave spectroscopy. As a result, most aromatic species detected with radioastronomy thus far are cyano-substituted derivatives, which feature large permanent dipoles and therefore serve as bright proxies for the corresponding bare species. Recent detections of note include isomers of 3-ring cyano-acenaphthylene (16, 18), isomers of 4-ring cyano-pyrene (12, 13), and the 7-ring cyanocoronene molecule (14). Only three bare polar PAHs have been detected in space to date: the 2-ring indene molecule (10) and the 3-ring cyclopent[*cd*]indene (19) and phenalene (17) molecules. While astrochemical detections of the bare 3-ring PAHs acenaphthene, acenaphthylene, and fluorene have not yet been reported, the detection of cyano-substituted acenaphthylene and other bare 3-ring species is a strong indicator that these molecules are present in space as well.

Laboratory studies that rotationally resolve vibrational bands of PAHs with three or more rings remain relatively scarce, particularly at the LWIR wavelengths where most AIBs lie. Several early studies have focused on the 2-ring PAH naphthalene. Hewett *et al.* first reported rotationally resolved continuous-wave mid-IR spectroscopy of naphthalene near 3 µm (20); the same vibrational band was subsequently revisited with CE-FCS by Spaun *et al.* (21). The rotationally resolved structures of both naphthalene (22) and another 2-ring PAH, azulene (23), have also been reported in the far-IR using Fourier transform (FT) spectroscopy performed at synchrotron facilities. More recently, Chawananon *et al.* carried out high-resolution continuous-wave mid-IR spectroscopy on jet-cooled naphthalene, biphenyl, and 1,5-naphthyridine molecules (24), as well as the nitrogen-substituted PAHs quinoline, isoquinoline, quinazoline, and quinoxaline (25). Finally, the 4-ring molecule pyrene, whose LWIR cavity-enhanced absorption spectrum near 8.5 µm was recorded by Brumfield *et al.* (26), remains the largest PAH for which a rotationally resolved IR gas-phase absorption spectrum has been reported.

In this work, we focus on the 3-ring species acenaphthene, acenaphthylene, and fluorene (Fig. 1). The rotational and centrifugal distortion constants for the ground vibrational states of these PAHs were reported to high precision via laboratory microwave spectroscopy by Thorwirth *et al.* (27). Prior vibrational spectroscopy, on the other hand, is limited to: low-resolution matrix isolation IR spectroscopy of fluorene and acenaphthylene (28–30), gas-phase FT absorption spectroscopy (31, 32) of all three species, and IR-UV ion dip spectroscopy of jet-cooled acenaphthene (33). These studies provide valuable information on the IR-active vibrational spectra of these molecules but suffer from limitations in spectral resolution and matrix-induced spectral shifts (34).

Here, we use our newly commissioned cavity-enhanced frequency comb spectrometer (35) to report the high-resolution rovibrationally resolved spectra of cryogenically cooled acenaphthene, acenaphthylene, and fluorene in the LWIR near 7 µm. Full resolution of rovibrational structure in molecules with 20 atoms or more remains technically challenging, and optical frequency combs are one of only a handful of technologies that can bring this goal within reach (36–38). Frequency combs are broadband light sources whose frequency spectra consist of narrow, evenly spaced “comb teeth” that act as thousands of individual stable lasers lasing synchronously. In CE-FCS, we couple a comb’s spectral lines into the resonant modes of an optical cavity containing the absorber of interest (39–42). The cavity increases the pathlength of light through the sample – and therefore the absorption sensitivity – by a factor proportional to its finesse. We record the attenuation of individual comb teeth due to absorption by the sample using a high-resolution spectrometer, here a scanning cart FT interferometer. CE-FCS therefore combines excellent frequency resolution ultimately determined by the comb tooth linewidth, extremely high absorption sensitivity via cavity enhancement, and broadband detection across the comb spectrum. We combine CE-FCS with cryogenic buffer gas cooling of target molecules to temperatures of 4–10 K to alleviate spectral congestion and narrow Doppler linewidths, allowing for the collection of highly resolved rovibrational spectra.

Our LWIR CE-FCS spectra of acenaphthene, acenaphthylene, and fluorene constrain observed vibrational band centers to the $1 \times 10^{-4}$ $cm^{-1}$ (3 MHz) level and vibrational excited-state rotational constants to the 100 kHz ($3 \times 10^{-6}$ $cm^{-1}$) level. Although the ground-state rotational constants of the specific molecules considered here are already available from the literature (27), our approach demonstrates that high-quality rotational constants can be obtained from LWIR CE-FCS data for a broad class of large, low-vapor-pressure PAHs. High-resolution LWIR absorption spectra can inform both laboratory microwave experiments and subsequent observational searches both in the IR and at radio frequencies; we make a preliminary comparison between our data and IR telescope data herein. This methodology can also be easily extended to nonpolar species not amenable to microwave spectroscopy, as well as the larger family of astrochemically relevant PAHs with various degrees of branching, hydrogenation, and doping with heteroatoms.

## Results and Discussion

**Overall vibrational structure.** Figure 2 presents anharmonic vibrational spectra of acenaphthene, acenaphthylene, and fluorene calculated with density functional theory (DFT) and second-order vibrational perturbation theory (VPT2) at the B3LYP/N07D and B3LYP/cc-pVTZ levels. The spectral window plotted in Fig. 2 represents the full tuning range of our LWIR comb source while the shaded purple regions indicate the 1360–1450 $cm^{-1}$ spectral region considered in this work, where all three molecules are predicted to evidence a manifold of strong vibrational transitions. See SI Appendix, Sections S1 and S2 for calculated ground-state geometries and anharmonic fundamental frequencies.

Table 1 summarizes all vibrational band centers observed experimentally, along with mode assignments and corresponding calculated anharmonic vibrational frequencies. Calculated vibrational mode displacements for the observed fundamental bands and constituent modes of combination bands are illustrated in SI Appendix, Section S3. Note that we follow the vibrational mode label notation defined by Herzberg, wherein modes are ordered first by irreducible representation in the $C_{2v}$ point group and then in decreasing order of frequency (43). Bands that are too weak to fit or are obstructed by water absorption are marked with a *w* in Table 1; we report only the approximate band center in these cases.

Mode assignments are made by comparison to calculations using a combination of vibrational symmetry, band center, and intensity. We first assign the vibrational symmetry of a given observed band by inspection of its rovibrational profile. For all three $C_{2v}$ molecules studied here, vibrational bands with $A_1$ symmetry are b-type transitions that feature no distinct central Q branch, while $B_1$ and $B_2$ symmetry bands are c-type and a-type transitions, respectively, that both support central Q branches. We then assign each band to a vibrational mode of the correct symmetry that appears in both B3LYP/N07D and B3LYP/cc-pVTZ calculations with reasonable calculated band center and absorption intensity. We find, qualitatively, that B3LYP/N07D provides better agreement for band centers while B3LYP/cc-pVTZ better represents intensities. Overall, the DFT VPT2 calculations show solid agreement with experimental data, with band centers for the fundamental modes lying within 0.4–14.1 $cm^{-1}$ of experiment with B3LYP/N07D and 0.2–13.6 $cm^{-1}$ with B3LYP/cc-pVTZ. The predicted band centers of combination bands deviate by up to 15 $cm^{-1}$ with B3LYP/N07D and up to 51 $cm^{-1}$ with B3LYP/cc-pVTZ.

**Rovibrationally resolved spectra and simulations.** Experimental CE-FCS spectra of cryogenically cooled acenaphthene, acenaphthylene, and fluorene are plotted as black traces in Figs. 3–5, with zoomed-in views of representative rovibrational structure provided in SI Appendix, Section S4. We report all cavity-enhanced absorption spectra using the Taylor series approximation of the Beer–Bouguer–Lambert law, as $A(\nu) = 1 - T(\nu)/T_0(\nu)$, where $T(\nu)$ is the cavity transmission spectrum and $T_0(\nu)$ is a reference transmission spectrum constructed via moving-average smoothing of $T(\nu)$.

We fit the rovibrational spectrum of each band of each molecule using the Watson A-reduced Hamiltonian implemented in the PGOPHER software package (44). All three molecules are asymmetric tops, with acenaphthene and acenaphthylene being near-oblate and fluorene near-prolate. We fit each simulation to a linelist of experimental transition frequencies to extract spectroscopic constants. The final fitted rovibrational spectra are plotted with inverted purple and green traces in Figs. 3–5. We convolve the simulated spectra of acenaphthene, acenaphthylene, and fluorene with Gaussian lineshapes of $4.3 \times 10^{-4}$ $cm^{-1}$, $4.5 \times 10^{-4}$ $cm^{-1}$, and $4.3 \times 10^{-4}$ $cm^{-1}$ full width at half maximum (FWHM), respectively, to match observed experimental linewidths. The simulated traces plotted in Figs. 3–5 have additionally been converted from the absorption cross section produced by PGOPHER to a cavity-enhanced absorption signal as detailed in SI Appendix, Section S5. Spectroscopic constants extracted from fitting the vibrational bands of each molecule are summarized in Tables 2–4; calculated excited-state rotational constants are reported in SI Appendix, Section S6 for comparison.

In all rovibrational simulations performed herein, the ground vibrational state rotational constants ($A''$, $B''$, and $C''$) and quartic centrifugal distortion constants ($\Delta_J''$, $\Delta_{JK}''$, $\Delta_K''$, $\delta_J''$, and $\delta_K''$) are held fixed at the values reported by Thorwirth *et al.* (27). The vibrational excited-state rotational constants ($A'$, $B'$, and $C'$) and vibrational band center ($\nu_0$) are then floated to fit the simulation to experimental data using PGOPHER’s least-squares fitting routine. We find that floating vibrational excited-state quartic centrifugal distortion constants does not noticeably improve the fits; these distortion constants are therefore held fixed at the ground vibrational state values from Thorwirth *et al.* (27). Rovibrational fitting is performed iteratively: only the lowest-$J$ transitions are included in the initial fit to yield the initial guess for $A'$, $B'$, and $C'$, then higher-$J$ transitions are added systematically to improve the fit. We also deploy combination differences as a useful jumping-off point and tool for absolute assignment of overlapping transitions.

To quantify the fit quality of each rovibrational band, we define the root mean square (RMS) error in the simulated transition frequencies as:

$$\text{RMS} = \sqrt{\frac{\sum_{i}^{n_{\text{obs}}} \left(\nu_{\text{obs},i} - \nu_{\text{sim},i}\right)^2}{n_{\text{obs}} - n_{\text{par}}}} \tag{1}$$

where $\nu_{\text{obs},i}$ and $\nu_{\text{sim},i}$ are the observed and simulated frequencies of the $i^{\text{th}}$ transition, $n_{\text{obs}}$ is the number of transitions included in the fit, and $n_{\text{par}}$ is the number of floated parameters. RMS values for each band are reported in Tables 2–4 and fall in the range of $8.5 \times 10^{-5}$ to $2.3 \times 10^{-4}$ $\text{cm}^{-1}$ (2.5 to 6.9 MHz). These values exceed the average uncertainty in experimental peak positions of $3 \times 10^{-5}$ $\text{cm}^{-1}$ (0.9 MHz), as determined by fitting molecular transitions with dispersive lineshapes; see SI Appendix, Section S7. The uncertainties in our extracted vibrational band centers and excited-state rotational constants are therefore limited by the fit quality rather than uncertainty in the experimental positions of individual rovibrational lines. The error reported for each constant in Tables 2–4 therefore represents the standard deviation in that quantity arising directly from the fit.

Our rovibrationally resolved experimental spectra allow us to characterize the rotational and translational temperatures of PAHs achieved via cryogenic buffer gas cooling. Rotational temperatures are found to lie in the range $T_{\text{rot}}$ ~ 6–8 K based on comparison with simulated rovibrational band envelopes. Meanwhile, we observe translational temperatures of $T_{\text{trans}}$ ~ 27–31 K based on fitting the Doppler-broadened lineshapes of isolated rovibrational transitions with a dispersive profile; see SI Appendix, Sections S7 and S8 for more details. We attribute the discrepancy between translational and rotational temperatures to a net flow of molecules out of the buffer gas cell in both directions along the cavity axis. This effect leads to Doppler broadening beyond what is expected from the thermal Maxwell–Boltzmann distribution and therefore an apparent increase in translational temperature, as has been noted under similar conditions by Chan *et al.* (45).

In the following sections, we briefly summarize our most confident band assignments and refer the reader to Table 1 for comparison of experimental parameters with calculated band centers and intensities. We discuss tentative band assignments in more detail.

**Acenaphthene.** Figure 3 plots the rovibrational bands of acenaphthene observed in the 1360–1450 $cm^{-1}$ window. Four of these bands are sufficiently strong and well-resolved to fit and extract band centers and excited-state rotational constants as summarized in Table 2: $\nu_{26} + \nu_{27}$ ($A_1$ sym., out-of-plane C–H wag + out-of-plane skeletal twist), $\nu_{10}$ ($A_1$ sym., in-plane ring deformation + C–H bend), $\nu_9$ ($A_1$ sym., in-plane C–H bend), and $\nu_{49}$ ($B_2$ sym., $CH_2$ scissoring).

Figure 3a plots two overlapping bands with experimental band centers of 1372.226488(27) and 1372.884702(20) $cm^{-1}$. We perform a combined fit of these two bands in PGOPHER. Neither band features a central Q branch, indicating that both are of $A_1$ symmetry. We assign the higher-frequency and more intense of these two bands to the $A_1$-symmetric $\nu_{10}$ fundamental. The lack of a second fundamental mode expected in this region makes the assignment of the weaker, lower-frequency band more challenging. We identify the $\nu_{26} + \nu_{27}$ and $\nu_{34} + \nu_{39}$ combination bands as two potential $A_1$-symmetric assignments for this band. These combination bands are predicted by B3LYP/N07D to lie at 1357 and 1358 $cm^{-1}$, respectively, while B3LYP/cc-pVTZ predicts them both at 1393 $cm^{-1}$. We ultimately assign the observed band as $\nu_{26} + \nu_{27}$ based on the expected stronger intensity of this band at the B3LYP/cc-pVTZ level of theory. It is also possible that this band is a higher-order combination band or overtone beyond the scope of our VPT2 calculations.

Figure 3b plots an isolated band of acenaphthene centered at 1427.604764(17) $cm^{-1}$ that we assign to the $A_1$-symmetric $\nu_9$ fundamental based on its center frequency as well as its lack of a central Q branch. Figure 3c plots the highest-frequency band among the fitted bands, observed at 1435.461602(26) $cm^{-1}$, which we assign to the $B_2$-symmetric $\nu_{49}$ fundamental owing to the presence of a patterned Q branch.

Two other observed bands of acenaphthene assigned as $\nu_8$ ($A_1$ sym., in-plane C–H bend + C–C stretch) and $\nu_{33} + \nu_{39}$ ($A_1$ sym., out-of-plane C–H wag + out-of-plane skeletal deformation) suffer from weak intensity and obstruction by atmospheric water absorption and are therefore not fit to extract spectroscopic constants. Spectra of these weaker bands are reported in SI Appendix, Section S9; $\nu_8$ can also be observed overlapping the high-frequency shoulder of the $\nu_{49}$ band in Fig. 3c. The $\nu_8$ band lies near 1436.8 $cm^{-1}$ and is largely obstructed by water absorption, so we observe only the blue edge of its R branch. It is nonetheless straightforward to assign, as both B3LYP/N07D and B3LYP/cc-pVTZ predict the $\nu_8$ fundamental to lie at 1437 $cm^{-1}$. Finally, we observe a very weak absorption band near 1433.0 $cm^{-1}$ without a central Q branch that we tentatively assign as the $A_1$-symmetric $\nu_{33} + \nu_{39}$ combination band. This band is predicted at 1429 and 1474 $cm^{-1}$ by B3LYP/N07D and B3LYP/cc-pVTZ, respectively.

To our knowledge, these data represent the first rotationally resolved vibrational spectra of acenaphthene. The only previously reported bands in this region were unresolved features observed at 1366 $cm^{-1}$ by Semmler *et al.* (32) using FT spectroscopy with 8 $cm^{-1}$ spectral resolution and at 1363 $cm^{-1}$ by Lemmens *et al.* (33) using IR-UV ion dip spectroscopy in a supersonic jet with 14 $cm^{-1}$ resolution. These prior measurements almost certainly correspond to the unresolved $\nu_{26} + \nu_{27}$ and $\nu_{10}$ bands which we observe 6–9 $cm^{-1}$ to the blue near 1372 $cm^{-1}$, well within the quoted uncertainty of the prior studies.

**Acenaphthylene.** Figure 4 plots the fitted rovibrational bands of acenaphthylene within the spectral range 1360–1450 $cm^{-1}$. We are able to fit three strong, well-resolved bands assigned as $\nu_{44}$ ($B_2$ sym.), $\nu_9$ ($A_1$ sym.), and $\nu_8$ ($A_1$ sym.); all three have in-plane C–H bend + C–C stretch character. Extracted band centers and excited-state rotational constants are reported in Table 3.

Figure 4a plots the lowest-frequency observed band centered at 1389.716191(22) $cm^{-1}$. This band features a patterned Q branch, indicative of $B_2$ symmetry. We therefore assign it to the $\nu_{44}$ fundamental, which is the only $B_2$-symmetric mode that both levels of theory place within 5 $cm^{-1}$ of the observed band center. We also observe two strong, overlapping bands between 1426 and 1432 $cm^{-1}$ (Fig. 4b). Neither band features a central Q branch, suggesting that both are of $A_1$ symmetry. We assign the lower-frequency band observed at 1427.643621(35) $cm^{-1}$ to the $\nu_9$ fundamental and the higher-frequency band at 1430.273860(35) $cm^{-1}$ to the $\nu_8$ fundamental. We perform a combined fit of these two bands, excluding the high-*J* transitions of the $\nu_9$ R branch and $\nu_8$ P branch to minimize line assignment errors.

We also observe bands near 1402.1 $cm^{-1}$, 1425.5 $cm^{-1}$, and 1434.2 $cm^{-1}$ that are too weak to fit (see SI Appendix, Section S9). We tentatively assign these bands, respectively, to the $\nu_{20} + \nu_{34}$ ($B_2$ sym., out-of-plane C–H wag + out-of-plane skeletal deformation), $\nu_{28} + \nu_{34}$ ($A_1$ sym., out-of-plane C–H wag + out-of-plane skeletal deformation), and $\nu_{15} + \nu_{19}$ ($A_1$ sym., in-plane skeletal deformation) combination bands. The $\nu_{20} + \nu_{34}$ band is the most intense $B_2$-symmetric combination band in this region, placed at 1416 $cm^{-1}$ with B3LYP/N07D and at 1453 $cm^{-1}$ with B3LYP/cc-pVTZ, which lies > 50 $cm^{-1}$ from the observed 1402.1 $cm^{-1}$ band center. This discrepancy in band center may again reflect the involvement of states with more than two quanta of vibrational excitation, which our present VPT2 calculations cannot capture.

To our knowledge, this work presents the first rovibrationally resolved spectrum of acenaphthylene in the LWIR. We can compare our data against the low-resolution vibrational spectroscopy of Banisaukas *et al.* (29) performed with FT spectroscopy in an Ar matrix. Banisaukas *et al.* report a band at 1390.1 $cm^{-1}$ – likely the $\nu_{44}$ fundamental we observe at 1389.716191(22) $cm^{-1}$ – as well as a band at 1428.6 $cm^{-1}$ that likely corresponds to unresolved, overlapping $\nu_9$ and $\nu_8$ bands. The $\nu_{20} + \nu_{34}$, $\nu_{28} + \nu_{34}$, and $\nu_{15} + \nu_{19}$ combination bands are reported for the first time herein.

**Fluorene.** We observe four rovibrational bands of fluorene from 1400 to 1450 $cm^{-1}$, as plotted in Fig. 5 and SI Appendix, Section S9. Two of the bands, $\nu_{10}$ ($A_1$ sym., $CH_2$ scissoring) and $\nu_{24} + \nu_{40}$ ($B_2$ sym., out-of-plane C–H wag + out-of-plane skeletal deformation), are fit to extract band centers and excited-state rotational constants. The spectroscopic constants for these two bands are reported in Table 4.

Figure 5a plots the band centered at 1415.370486(19) $cm^{-1}$, whose lack of a central Q branch points to $A_1$ symmetry. We assign this band to the $\nu_{10}$ fundamental. We also observe a patterned Q branch centered at 1417.4 $cm^{-1}$ that overlaps the blue edge of the $\nu_{10}$ R branch. We therefore exclude the higher-*J* transitions of the $\nu_{10}$ R branch from our band fitting. We tentatively assign the overlapping band as the $\nu_{29} + \nu_{37}$ combination band ($B_2$ sym., out-of-plane skeletal twist + out-of-plane C–H wag), which is predicted to fall at 1417 $cm^{-1}$ with B3LYP/N07D, whereas B3LYP/cc-pVTZ places this combination band at 1446 $cm^{-1}$.

Figure 5b plots a band observed at 1440.8531731(90) $cm^{-1}$, which shows a patterned Q branch indicative of $B_2$ symmetry. We assign this band to the $\nu_{24} + \nu_{40}$ combination band, predicted at 1440 $cm^{-1}$ by B3LYP/N07D. Although B3LYP/cc-pVTZ places this band at 1491 $cm^{-1}$, this band is the only $B_2$-symmetric combination band of considerable intensity predicted by B3LYP/N07D in this region.

A final band that we observe without fitting is a very weak transition at 1427.1 $cm^{-1}$ that lacks a central Q branch, pointing to $A_1$ symmetry (see SI Appendix, Fig. S8). We tentatively assign this band to the $\nu_{60} + \nu_{61}$ combination band ($A_1$ sym., in-plane ring deformation), which is predicted at 1428 $cm^{-1}$ by B3LYP/N07D and at 1434 $cm^{-1}$ by B3LYP/cc-pVTZ.

It is worthwhile to compare our assignments to earlier low-resolution spectroscopy of fluorene. The FT spectra of Semmler *et al.* (32) feature a band at 1412 $cm^{-1}$, which falls within 3 $cm^{-1}$ of our assigned $\nu_{10}$ band, well within the spectral resolution of the prior work. Likewise, Chakraborty *et al.* (31) performed FT spectroscopy of gas-phase fluorene in a heated gas cell and reported the $\nu_{10}$ fundamental at 1420.2 $cm^{-1}$, ~5 $cm^{-1}$ to the blue of our $\nu_{10}$ band center and again within the resolution of the prior work, particularly given spectral broadening at higher molecular temperatures. To our knowledge, no prior work has reported the $\nu_{29} + \nu_{37}$, $\nu_{60} + \nu_{61}$, and $\nu_{24} + \nu_{40}$ combination bands we observe and assign herein.

**Astronomical implications.** Comparison of astronomical observations with our experimental results sheds some light on the nature of the small PAH vibrational modes that are likely to give rise to AIBs. Figure 6 compares the absorption spectra of acenaphthene, acenaphthylene, and fluorene obtained in this work with the AIB emission of the Orion Bar photodissociation region (PDR) observed with the Mid-Infrared Instrument Medium Resolution Spectrometer (MIRI-MRS) of the James Webb Space Telescope (JWST) reproduced from Chown *et al.* (46). The plotted absorption traces are PGOPHER simulations at a rotational temperature of 6 K, broadened by 0.5 $cm^{-1}$ FWHM to match the MIRI-MRS resolution near 7 µm. Each molecule’s trace is individually normalized for ease of plotting, so intensities are arbitrary between laboratory and astronomical traces. AIB emission spectra are presented from two regions of the Orion Bar: the atomic PDR that is most exposed to UV radiation and the third dissociation front (DF3), which lies deeper in the cloud.

Amiot *et al.* (47) recently argued that as DF3 is more shielded from ionizing radiation, its AIB emission features might be attributable to neutral PAHs. We expect hot AIB emission features to be red-shifted relative to our cold absorption spectra (48). For instance, the DF3 spectrum reproduced in Fig. 6 features a shoulder at ~1381 $cm^{-1}$ (7.24 µm; lefthand blue star in Fig. 6) that lies 9 $cm^{-1}$ to the red of the $\nu_{44}$ band of acenaphthylene at 1389.7162 $cm^{-1}$. Similarly, the weak DF3 feature at ~1418 $cm^{-1}$ (7.05 µm; righthand blue star in Fig. 6) lies ~10 $cm^{-1}$ to the red of the $\nu_9$ and $\nu_8$ bands of acenaphthylene at 1427.6436 and 1430.2739 $cm^{-1}$ and the $\nu_9$ band of acenaphthene at 1427.6048 $cm^{-1}$. These AIB features from 1381–1418 $cm^{-1}$ (7.05–7.24 µm) have been assigned to aromatic C–C stretching and in-plane C–H bending motions, the same character we find for the modes assigned in our spectra (47).

Two additional features in the DF3 spectrum at 1459 $cm^{-1}$ (6.85 µm) and 1440 $cm^{-1}$ (6.94 µm) – see red stars in Fig. 6 – have been assigned as aliphatic C–H bending modes (47). In the present work, only acenaphthene and fluorene feature aliphatic methylene groups in their five-membered rings. The $CH_2$ scissoring modes of acenaphthene ($\nu_{49}$, 1435.4616 $cm^{-1}$) and fluorene ($\nu_{10}$, 1415.3705 $cm^{-1}$) lie to the red of both aliphatic DF3 features and would likely shift further to the red once accounting for emission. Methylene groups are therefore unlikely to account for the aliphatic emission features at 6.85 and 6.94 µm and would instead be expected to contribute to the spectral congestion in the 1408–1429 $cm^{-1}$ (7.0–7.1 µm) region along with the aromatic modes.

While this comparison by no means provides a definitive assignment of any AIB feature observed in the photodissociation region of the Orion Bar, it does suggest that small neutral PAHs feature band positions and mode characters consistent with the emission features underpinning the 1370–1430 $cm^{-1}$ (7.0–7.3 µm) AIBs.

## Conclusion

In summary, we report the first rovibrationally resolved structure of three 3-ring PAHs of astrochemical relevance in the LWIR near 7 µm. Our spectra of acenaphthene, acenaphthylene, and fluorene are free of any matrix shifts, allowing for the determination of absolute vibrational band centers. The high resolution and sensitivity of our instrument make it possible to disentangle and fit overlapping rovibrational bands. Resolving rovibrational structure allows us to report excited-state rotational constants with high precision and, perhaps more importantly, to determine band symmetries immediately and unambiguously, which greatly facilitates vibrational mode assignments.

The absolute vibrational band centers, rotational constants, relative band intensities, and mode assignments for the 3-ring PAHs in this work provide important benchmarks to improve vibrational models of these molecules. Such models underpin calculations of vibrational emission spectra for comparison with astronomical observations in the infrared (49). Many spectral features observed herein, particularly the positions of combination bands, are in qualitative but not fully quantitative agreement with anharmonic DFT calculations. Calculations performed within the harmonic approximation – which represent much of the work in the field – are likely to perform even more poorly. Vibrational resonances can perturb band positions and intensities more strongly than our VPT2 calculations can capture, even in the small PAHs studied here at long wavelengths where the vibrational density of states is reasonably low (50). Experimental spectra are therefore essential to establish the ground truth, providing benchmarks against which improved anharmonic theories can be tested.

Laboratory measurements of these molecules are also essential to disentangle astronomical observations made by new facilities like JWST (46, 51–54). The comparison of our experimental data with the Orion Bar photodissociation region shows that the absorption bands of the PAH molecules presented, once red-shifted to emission temperatures, coincide nicely with the 7.0–7.3 µm substructure. This substructure is most prominent in the shielded, less UV-exposed layers of the photodissociation region, where small PAHs are likely to survive. Precise band positions can help with qualitative assignments of the AIB vibrational modes and also rule out specific candidate carriers. While our measurements feature much higher spectral resolution than JWST and other observatories, the convolved band profiles can still be incorporated into PAH mixture models and serve as low-temperature anchors for emission models.

Gas-phase studies of increasingly large and complex PAHs will prove crucial additions to the growing library of PAH spectra and simulations tabulated by projects like the NASA Ames PAH IR Spectroscopic Database (49). Our LWIR CE-FCS setup can be easily deployed to characterize a wide variety of PAHs, including cyano-substituted, hydrogenated, nitrogen-substituted, peri-condensed and cata-condensed species, to correlate specific vibrational features with different molecular classes. Rovibrational spectroscopy of more poorly studied PAHs can also constrain unknown rotational constants and thereby guide subsequent microwave lab spectroscopy and radioastronomy searches.

## Materials and Methods

Our experimental setup is detailed in a previous publication (35). In brief, LWIR comb light is coupled into a high-finesse Fabry–Pérot enhancement cavity which surrounds a cryogenic buffer gas cell (CBGC) enclosed within a vacuum chamber. Molecular samples are heated in an oven source for delivery to the CBGC where they are cooled via collisions with helium buffer gas. We record cavity-enhanced absorption spectra by directing the light transmitted through the cavity to a home-built scanning cart FT spectrometer.

**Molecular delivery and cooling.** Solid powder samples of acenaphthene (99%, Sigma-Aldrich Co.), acenaphthylene (>94%, Tokyo Chemical Industry Co.), and fluorene (98%, Sigma-Aldrich Co.) are obtained commercially and used without further purification. To deliver gas-phase molecules to the CBGC, 200–300 mg of a given PAH is loaded into a home-built copper oven whose design is based on prior demonstrations (55, 56). The oven is resistively heated with two silicon nitride igniters to warm the PAH samples to 60–75 °C for acenaphthene and acenaphthylene and 80 °C for fluorene (20–35 °C below the melting point of each PAH).

The oven nozzle is positioned at an aperture at the center of the front face of the CBGC, which is surrounded by an annular slit through which a continuous flow of 25–30 sccm of pre-cooled helium buffer gas passes. The flow of buffer gas and positioning of the oven nozzle are optimized prior to each experiment to maximize absorption signal. The CBGC is anchored to the 4 K stage of a two-stage helium cryocooler and maintains temperatures of 4–5 K throughout the measurements; it is protected from the radiant heat of the oven by a copper shield anchored to the 40 K stage of the same cryocooler. Helium buffer gas is pumped out using charcoal cryosorb plates anchored to the 4 K stage of the cryocooler.

**LWIR comb.** Our comb is based on a 1550 nm Er:fiber oscillator with a repetition rate of $f_{\text{rep}}$ ~ 93.4 MHz. The LWIR comb is produced via difference frequency generation (DFG) between the power arm, consisting of oscillator light amplified in Er:fiber, and the signal arm, wherein oscillator light is broadened in a highly nonlinear fiber and then amplified in Tm:fiber (57). The power and signal beams are combined in an orientation-patterned gallium phosphide (OP-GaP) DFG crystal to produce LWIR light. In this work, we use a 57.25 µm OP-GaP grating period, which yields ~28 mW of DFG light centered at 7500 nm with ~200 $\text{cm}^{-1}$ of instantaneous spectral bandwidth. As the DFG process passively cancels out the comb’s carrier-envelope offset frequency, $f_0$, we introduce our own $f_0$ using an acousto-optic modulator in the signal arm to optimize coupling of the comb into the enhancement cavity.

**Comb-cavity coupling and cavity-enhanced comb spectroscopy.** The Fabry–Pérot enhancement cavity is constructed from two plano-concave dielectric mirrors on ZnSe substrates with a 6 m radius of curvature (LohnStar Optics). The mirrors used here are the same as employed in our previous work (35) with cavity finesse of $F \sim 14000$ at 7000 nm (corresponding to mirror reflectivity $R \sim 99.978\%$) and $F \sim 7600$ at 7180 nm ($R \sim 99.96\%$). The cavity length is set near 53.4 cm such that the free spectral range ($FSR$) matches $FSR = 3 \times f_{\text{rep}}$, yielding 3:1 Vernier filtering of the comb light to an effective repetition rate near 280 MHz. We mode-match the LWIR comb light to the $\text{TEM}_{00}$ cavity spatial mode.

We use one of two bandpass filters ($6990 \pm 64$ nm or $7180 \pm 180$ nm) to select a small portion of the LWIR light for coupling into the Fabry–Pérot enhancement cavity. The bandpass filter limits the comb bandwidth to a spectral region over which the cavity mirrors do not experience too much dispersion, so the *FSR* is reasonably constant and cavity-comb locking is more robust. We employ two locks to achieve cavity-comb coupling and absolute frequency stabilization. A Pound–Drever–Hall lock feeds back onto the comb oscillator length such that the comb $f_{\text{rep}}$ follows the cavity *FSR*. A second phase lock feeds back onto the enhancement cavity length to stabilize the $16^{\text{th}}$ harmonic of $f_{\text{rep}}$ to an absolute radiofrequency reference derived from a rubidium atomic clock. This scheme yields continuous transmission of comb light through the cavity, which is then aligned into the FT spectrometer. As described previously (35), our FT spectrometer is a home-built Michelson interferometer with a nominal spectral resolution of 75 MHz, sufficient to distinguish individual teeth in the Vernier-filtered comb spectrum. The resulting spectra are therefore instrument-lineshape-free with frequency resolution ultimately limited only by the comb tooth linewidth (58, 59).

The entire beam path from comb source to FT spectrometer is enclosed in a box that is purged with nitrogen to reduce the absorption of light by atmospheric water.

**Data acquisition and processing.** LWIR interferogram traces are Fourier transformed and processed to yield absorption spectra as described previously (35). We interleave spectra acquired at 68 stepped values of $f_{\text{rep}}$, resulting in ~4 MHz point sampling of molecular absorption lineshapes. For each molecule studied herein, three or four $f_{\text{rep}}$ scans are averaged over a collection period of 60–90 minutes for each of the two separate spectral windows. We remove baseline oscillations from etalons by filtering out known etalon frequencies in the frequency-domain cavity-transmission spectrum, $T(\nu)$. We additionally filter the final $A(\nu) = 1 - T(\nu)/T_0(\nu)$ absorption spectrum to remove any remaining etalons in the baseline.

**DFT calculations.** We perform DFT calculations using the Gaussian 16 software package (60) to find optimized geometries and anharmonic VPT2 mode frequencies and vibrational excited-state rotational constants for the ground electronic states of acenaphthene, acenaphthylene, and fluorene. Calculations are performed with the B3LYP functional (61, 62) and the N07D (63, 64) and cc-pVTZ basis sets (65). These methods are chosen based on reports of high accuracy in the calculation of PAH vibrational band centers and absorption intensities (66). The VPT2 calculations account for combination bands and overtones with up to two quanta.

## Acknowledgments

Marissa L. Weichman acknowledges financial support for this work from the U.S. National Science Foundation under Award No. AST-2307443 and the Research Corporation for Science Advancement under Cottrell Scholar Award No. CS-CSA-2025-008. We thank Glenn Atkinson,

Patrick Bradshaw, and Matt Komor of the Princeton University Physics Department Machine Shop for their help in constructing the molecular oven source.

# Figures and Tables

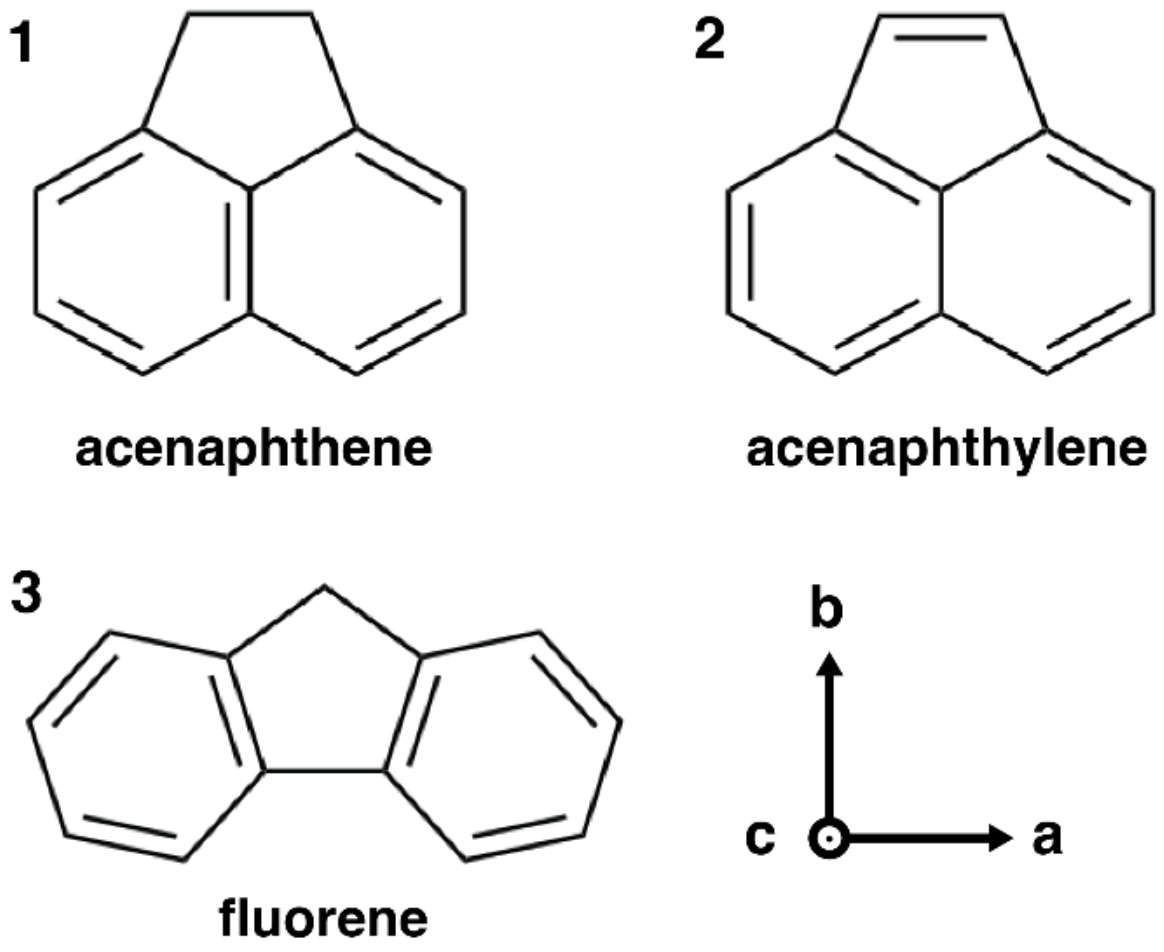

**Figure 1.** Three-ring PAHs studied herein. All three molecules are asymmetric tops with $C_{2v}$ symmetry and permanent dipole moments aligned along the *b*-axis.

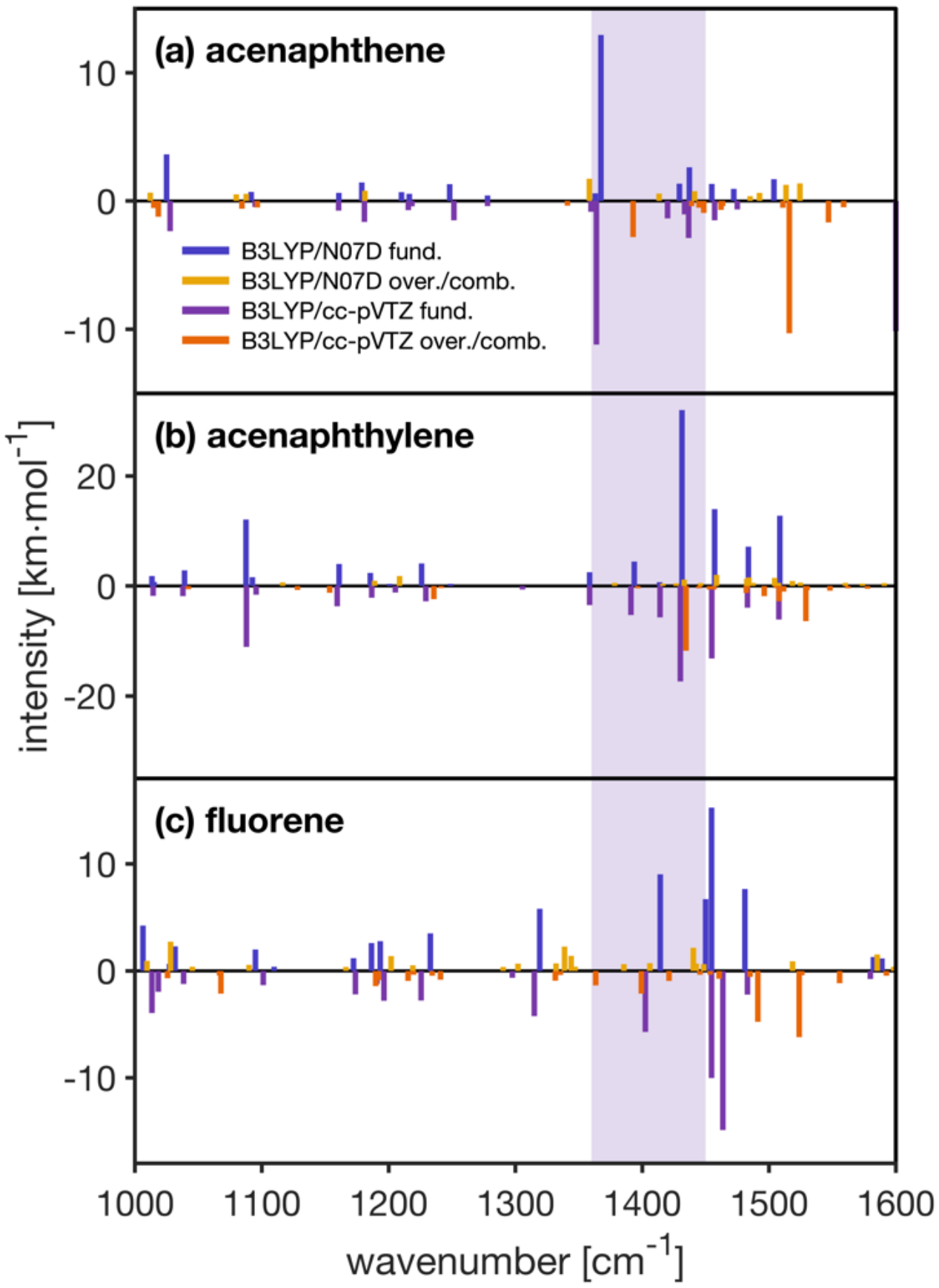

**Figure 2.** Vibrational absorption spectra in the 1000–1600 cm$^{-1}$ window calculated with B3LYP/N07D (positive-going stick spectra) and B3LYP/cc-pVTZ (inverted stick spectra) for (a) acenaphthene, (b) acenaphthylene, and (c) fluorene. Fundamental vibrational transitions are plotted in blue and purple, while overtones and combination bands are plotted in yellow and orange. Pale purple shaded regions indicate the 1360–1450 cm$^{-1}$ spectral window considered in this work, where all three molecules are predicted to evidence strong vibrational transitions.

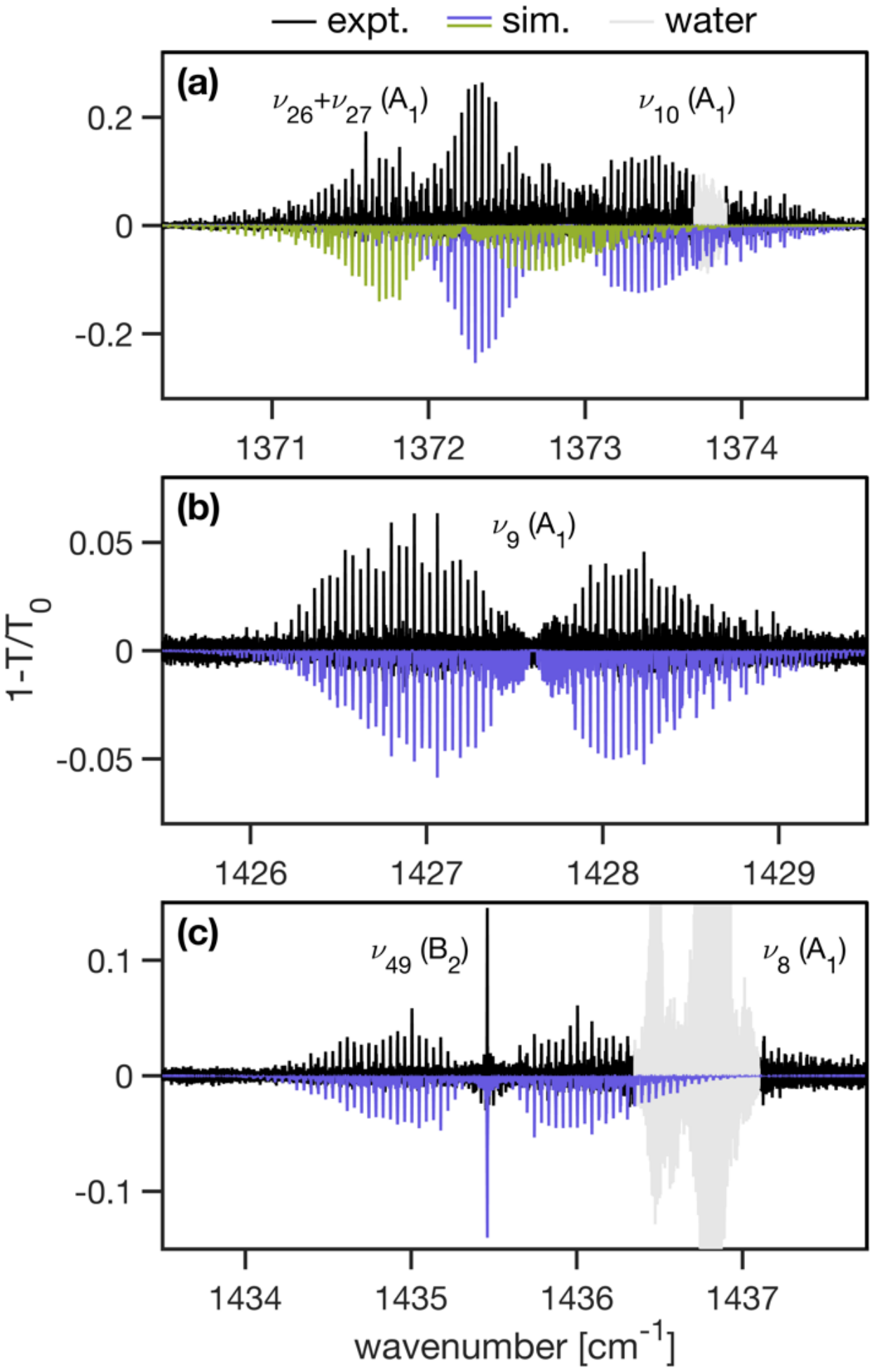

**Figure 3.** Comparison of experimental CE-FCS spectra of acenaphthene (black traces) with rovibrational simulations performed in PGOPHER (inverted purple and green traces). Grayed-out regions are somewhat obscured by atmospheric water absorption. Zoomed-in rovibrational structure of each band is illustrated in SI Appendix, Fig. S2.

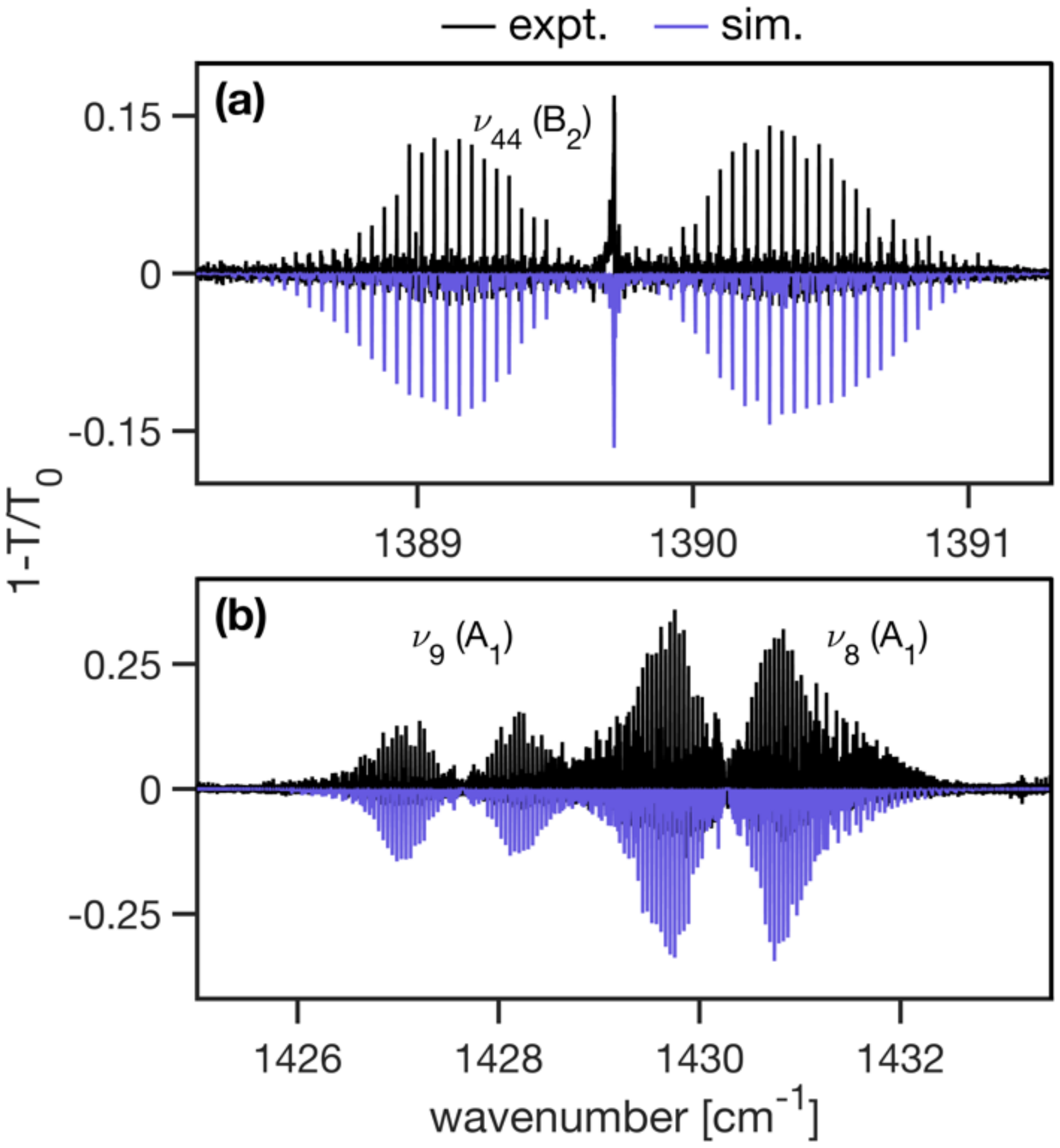

**Figure 4.** Comparison of experimental CE-FCS spectra of acenaphthylene (black traces) with rovibrational simulations performed in PGOPHER (inverted purple traces). Zoomed-in rovibrational structure of each band is illustrated in SI Appendix, Fig. S3.

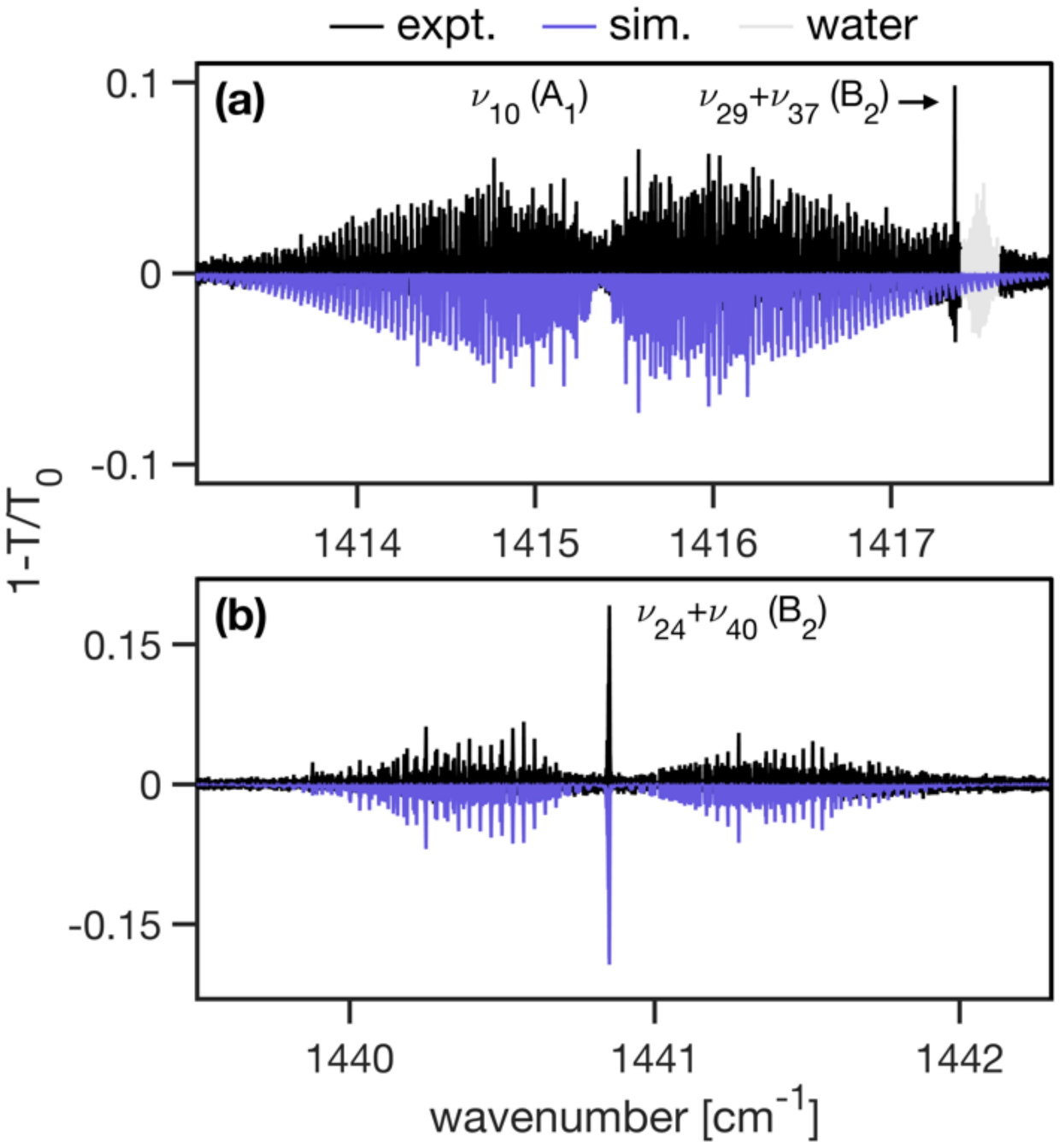

**Figure 5.** Comparison of experimental CE-FCS spectra of fluorene (black traces) with rovibrational simulations performed in PGOPHER (inverted purple traces). Grayed-out regions are somewhat obscured by atmospheric water absorption. Zoomed-in rovibrational structure of each band is illustrated in SI Appendix, Fig. S4.

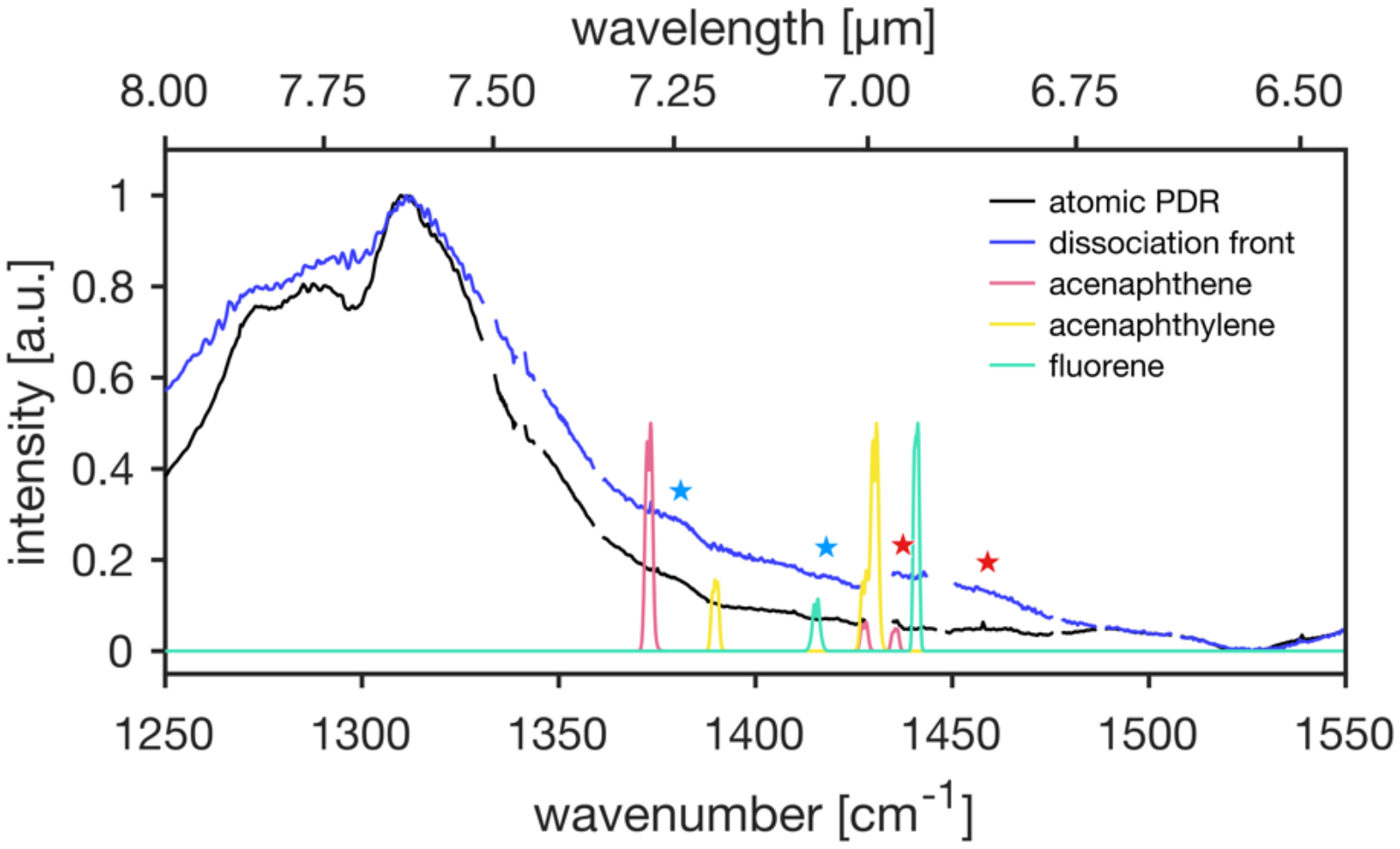

**Figure 6.** Comparison of LWIR absorption spectra obtained in the present work with AIB emission data from the Orion Bar acquired with the JWST MIRI-MRS instrument, reproduced from Ref. (46). Spectra from the more strongly irradiated atomic photodissociation region (PDR) and the more shielded dissociation front (DF3) are plotted in black and blue, respectively. The JWST traces are plotted with arbitrary intensity units, and known atomic and $H_2$ emission lines are masked. Blue and red stars mark the aromatic and aliphatic DF3 features, respectively. The pink, yellow, and green traces plot the PGOPHER simulations for acenaphthene, acenaphthylene, and fluorene, respectively, fit to the experimental CE-FCS data presented above in Figs. 3–5. Simulations are carried out at a rotational temperature of 6 K and presented as absorption features without accounting for emission redshifts; each trace is normalized independently. Simulations are convolved with a 0.5 $cm^{-1}$ FWHM Gaussian lineshape to match the resolution of the JWST MIRI-MRS near 1400 $cm^{-1}$.

**Table 1.** Comparison of the experimentally observed vibrational band centers of acenaphthene, acenaphthylene, and fluorene with anharmonic vibrational frequencies and intensities calculated with B3LYP/N07D and B3LYP/cc-pVTZ

| Expt. [$cm^{-1}$][a] | | Mode | Sym. | Calc. [$cm^{-1}$] | | Intensity [km/mol] | |
|---|---|---|---|---|---|---|---|
| | | | | N07D | cc-pVTZ | N07D | cc-pVTZ |
| **acenaphthene** | | | | | | | |
| 1372.2265[b] | | $\nu_{26} + \nu_{27}$ | $A_1$ | 1357 | 1393 | 0.1 | 2.8 |
| | | $\nu_{34} + \nu_{39}$ | $A_1$ | 1358 | 1393 | 1.7 | 0.2 |
| 1372.8847 | | $\nu_{10}$ | $A_1$ | 1367 | 1364 | 12.9 | 11.2 |
| 1427.6048 | | $\nu_9$ | $A_1$ | 1416 | 1420 | 0.1 | 1.4 |
| 1433.0 | *w* | $\nu_{33} + \nu_{39}$ | $A_1$ | 1429 | 1474 | 0.2 | 0.3 |
| 1435.4616 | | $\nu_{49}$ | $B_2$ | 1429 | 1433 | 1.4 | 1.0 |
| 1436.8 | *w* | $\nu_8$ | $A_1$ | 1437 | 1437 | 2.6 | 2.9 |
| **acenaphthylene** | | | | | | | |
| 1389.7162 | | $\nu_{44}$ | $B_2$ | 1394 | 1391 | 4.4 | 5.3 |
| 1402.1 | *w* | $\nu_{20} + \nu_{34}$ | $B_2$ | 1416 | 1453 | 0.4 | 0.7 |
| 1425.5 | *w* | $\nu_{28} + \nu_{34}$ | $A_1$ | 1427 | 1458 | 0.5 | 0.2 |
| 1427.6436 | | $\nu_9$ | $A_1$ | 1414 | 1414 | 0.7 | 5.7 |
| 1430.2739 | | $\nu_8$ | $A_1$ | 1431 | 1430 | 32.0 | 17.3 |
| 1434.2 | *w* | $\nu_{15} + \nu_{19}$ | $A_1$ | 1433 | 1434 | 1.2 | 11.8 |
| **fluorene** | | | | | | | |
| 1415.3705 | | $\nu_{10}$ | $A_1$ | 1414 | 1402 | 9.0 | 5.7 |
| 1417.4 | *w* | $\nu_{29} + \nu_{37}$ | $B_2$ | 1417 | 1446 | 0.3 | 0.3 |
| 1427.1 | *w* | $\nu_{60} + \nu_{61}$ | $A_1$ | 1428 | 1434 | 0.1 | 0.1 |
| 1440.8532 | | $\nu_{24} + \nu_{40}$ | $B_2$ | 1440 | 1491 | 2.2 | 4.8 |

[a] Experimental bands that are too weak or obscured to perform detailed rovibrational simulations are marked *w*; the centers of these bands are reported only to the nearest 0.1 $cm^{-1}$.

[b] Two potential assignments are given for this band here, though we make a tentative assignment of $\nu_{26} + \nu_{27}$. See the text for further discussion.

**Table 2.** Spectroscopic constants for acenaphthene obtained from fitting experimental rovibrational bands in PGOPHER

| | vibrational ground state[a] | $\nu_{26} + \nu_{27}$ | $\nu_{10}$ | $\nu_9$ | $\nu_{49}$ |
|---|---|---|---|---|---|
| band center [$cm^{-1}$] | 0 | 1372.226488(27)[b] | 1372.884702(20) | 1427.604764(17) | 1435.461602(26) |
| $A$ [MHz] | 1410.278918(26) | 1392.810(43) | 1409.1522(47) | 1410.554(33) | 1409.854(56) |
| $B$ [MHz] | 1193.865936(36) | 1205.455(34) | 1193.306(11) | 1192.610(22) | 1193.697(36) |
| $C$ [MHz] | 652.052803(17) | 652.6181(35) | 652.2630(30) | 651.9928(27) | 652.0063(50) |
| $\Delta_J \times 10^6$ [MHz] | 30.01(10) | | | | |
| $\Delta_{JK} \times 10^6$ [MHz] | –8.29(52) | | | | |
| $\Delta_K \times 10^6$ [MHz] | 21.23(42) | | | | |
| $\delta_J \times 10^6$ [MHz] | –3.234(46) | | | | |
| $\delta_K \times 10^6$ [MHz] | 4.51(91) | | | | |
| number of lines fit | | 515[c] | 515[c] | 204 | 116 |
| RMS [$cm^{-1}$] | | 0.00020 | 0.00020 | 0.00013 | 0.00015 |

[a] Spectroscopic constants for the vibrational ground state are taken from the work of Thorwirth *et al*. in Ref. (27).

[b] Uncertainties represent 1 standard deviation of the quantity obtained in the PGOPHER fit.

[c] Number of lines fit is shared between the $\nu_{26} + \nu_{27}$ and $\nu_{10}$ bands.

**Table 3.** Spectroscopic constants for acenaphthylene obtained from fitting experimental rovibrational bands in PGOPHER

| | vibrational ground state[a] | $\nu_{44}$ | $\nu_9$ | $\nu_8$ |
|---|---|---|---|---|
| band center [$cm^{-1}$] | 0 | 1389.716191(22)[b] | 1427.643621(35) | 1430.273860(35) |
| $A$ [MHz] | 1511.82605(12) | 1511.122(46) | 1511.593(13) | 1507.52(11) |
| $B$ [MHz] | 1220.63108(29) | 1220.134(26) | 1220.203(34) | 1221.501(66) |
| $C$ [MHz] | 675.529851(65) | 675.2981(34) | 675.177(11) | 675.001(12) |
| $\Delta_J \times 10^6$ [MHz] | 31.4(26) | | | |
| $\Delta_{JK} \times 10^6$ [MHz] | −50.9(68) | | | |
| $\Delta_K \times 10^6$ [MHz] | 22.5(44) | | | |
| $\delta_J \times 10^6$ [MHz] | −5.4(14) | | | |
| $\delta_K \times 10^6$ [MHz] | 4.5 | | | |
| number of lines fit | | 319 | 334[c] | 334[c] |
| RMS [$cm^{-1}$] | | 0.00021 | 0.00023 | 0.00023 |

[a] Spectroscopic constants for the vibrational ground state are taken from the work of Thorwirth *et al*. in Ref. (27).

[b] Uncertainties represent 1 standard deviation of the quantity obtained in the PGOPHER fit.

[c] Number of lines fit is shared between the $\nu_9$ and $\nu_8$ bands.

**Table 4.** Spectroscopic constants for fluorene obtained from fitting experimental rovibrational bands in PGOPHER

| | vibrational ground state[a] | $\nu_{10}$ | $\nu_{24} + \nu_{40}$ |
| --- | --- | --- | --- |
| band center [$cm^{-1}$] | 0 | 1415.370486(19)[b] | 1440.8531731(90) |
| $A$ [MHz] | 2176.210153(70) | 2176.344(12) | 2174.7326(79) |
| $B$ [MHz] | 586.653414(70) | 586.7636(53) | 586.5433(24) |
| $C$ [MHz] | 463.569028(20) | 463.7033(30) | 463.5974(16) |
| $\Delta_J \times 10^6$ [MHz] | 4.73(18) | | |
| $\Delta_{JK} \times 10^6$ [MHz] | –4.68(84) | | |
| $\Delta_K \times 10^6$ [MHz] | 98.4(11) | | |
| $\delta_J \times 10^6$ [MHz] | 1.243(88) | | |
| $\delta_K \times 10^6$ [MHz] | 17.5(31) | | |
| number of lines fit | | 258 | 295 |
| RMS [$cm^{-1}$] | | 0.00015 | 0.000085 |

[a] Spectroscopic constants for the vibrational ground state are taken from the work of Thorwirth *et al*. in Ref. (27).

[b] Uncertainties represent 1 standard deviation of the quantity obtained in the PGOPHER fit.

# Supporting Information for

## High-resolution rovibrational structure of 3-ring polycyclic aromatic hydrocarbons in the long-wave mid-infrared: Acenaphthene, acenaphthylene, and fluorene

Negar Baradaran,[1] Meijun Zou,[1] Tanay Nambiar,[1,†] Alan Chang,[1] Dominik Charczun,[1,‡] Kevin F. Lee,[2] Martin E. Fermann,[2] and Marissa L. Weichman[1,*]

[1] Department of Chemistry, Princeton University, Princeton, NJ 08544, USA

[2] IMRA America Inc., 1044 Woodridge Ave., Ann Arbor, MI 48105, USA

[†] Current address: Department of Chemistry, University of California, Berkeley, CA 94720, USA, and Chemical Sciences Division, Lawrence Berkeley National Laboratory, Berkeley, CA 94720, USA

[‡] Current address: Institute of Physics, Faculty of Physics, Astronomy and Informatics, Nicolaus Copernicus University in Toruń, Grudziądzka 5, 87-100 Toruń, Poland

[*] To whom correspondence may be addressed.

**E-mail:** weichman@princeton.edu

**This PDF file includes:**

Supporting text
Figures S1 to S8
Tables S1 to S10
Supplementary References

# Section S1. Calculated molecular geometries

**Table S1.** Optimized ground-state Cartesian coordinates of acenaphthene calculated with B3LYP/N07D

| **Center Number** | **Atom** | **Coordinates (Å)** | | |
|---|---|---|---|---|
| | | ***x*** | ***y*** | ***z*** |
| 1 | $C_1$ | 0.000000 | 0.000000 | −0.091389 |
| 2 | $C_2$ | 0.000000 | 0.000000 | 1.324099 |
| 3 | $C_3$ | 0.000000 | 1.175839 | −0.875300 |
| 4 | $C_4$ | 0.000000 | −1.175839 | −0.875300 |
| 5 | $C_5$ | 0.000000 | 2.398635 | −0.237978 |
| 6 | $C_6$ | 0.000000 | −2.398635 | −0.237978 |
| 7 | $C_7$ | 0.000000 | 2.429849 | 1.186610 |
| 8 | $C_8$ | 0.000000 | −2.429849 | 1.186610 |
| 9 | $C_9$ | 0.000000 | 1.276883 | 1.953738 |
| 10 | $C_{10}$ | 0.000000 | −1.276883 | 1.953738 |
| 11 | $C_{11}$ | 0.000000 | 0.784485 | −2.344052 |
| 12 | $C_{12}$ | 0.000000 | −0.784485 | −2.344052 |
| 13 | $H_1$ | 0.000000 | 3.333207 | −0.794749 |
| 14 | $H_2$ | 0.000000 | −3.333207 | −0.794749 |
| 15 | $H_3$ | 0.000000 | 3.396253 | 1.685552 |
| 16 | $H_4$ | 0.000000 | −3.396253 | 1.685552 |
| 17 | $H_5$ | 0.000000 | 1.344586 | 3.039471 |
| 18 | $H_6$ | 0.000000 | −1.344586 | 3.039471 |
| 19 | $H_7$ | −0.879077 | 1.185008 | −2.863255 |
| 20 | $H_8$ | 0.879077 | −1.185008 | −2.863255 |
| 21 | $H_9$ | 0.879077 | 1.185008 | −2.863255 |
| 22 | $H_{10}$ | −0.879077 | −1.185008 | −2.863255 |

**Table S2.** Optimized ground-state Cartesian coordinates of acenaphthylene calculated with B3LYP/N07D

| **Center Number** | **Atom** | **Coordinates (Å)** | | |
| --- | --- | --- | --- | --- |
| | | ***x*** | ***y*** | ***z*** |
| 1 | $C_1$ | 0.000000 | 2.432083 | 1.104428 |
| 2 | $C_2$ | 0.000000 | 1.283909 | 1.882111 |
| 3 | $C_3$ | 0.000000 | 0.000000 | 1.257327 |
| 4 | $C_4$ | 0.000000 | 0.000000 | −0.140914 |
| 5 | $C_5$ | 0.000000 | 1.162371 | −0.952554 |
| 6 | $C_6$ | 0.000000 | 2.392934 | −0.322015 |
| 7 | $C_7$ | 0.000000 | −1.283909 | 1.882111 |
| 8 | $C_8$ | 0.000000 | −1.162371 | −0.952554 |
| 9 | $C_9$ | 0.000000 | −2.392934 | −0.322015 |
| 10 | $C_{10}$ | 0.000000 | −2.432083 | 1.104428 |
| 11 | $C_{11}$ | 0.000000 | 0.683174 | −2.346213 |
| 12 | $C_{12}$ | 0.000000 | −0.683174 | −2.346213 |
| 13 | $H_1$ | 0.000000 | −1.362681 | 2.967074 |
| 14 | $H_2$ | 0.000000 | 3.401928 | 1.595701 |
| 15 | $H_3$ | 0.000000 | 1.362681 | 2.967074 |
| 16 | $H_4$ | 0.000000 | 3.325852 | −0.881665 |
| 17 | $H_5$ | 0.000000 | −3.325852 | −0.881665 |
| 18 | $H_6$ | 0.000000 | −3.401928 | 1.595701 |
| 19 | $H_7$ | 0.000000 | −1.318907 | −3.224892 |
| 20 | $H_8$ | 0.000000 | 1.318907 | −3.224892 |

**Table S3.** Optimized ground-state Cartesian coordinates of fluorene calculated with B3LYP/N07D

| **Center Number** | **Atom** | **Coordinates (Å)** | | |
| --- | --- | --- | --- | --- |
| | | ***x*** | ***y*** | ***z*** |
| 1 | $C_1$ | 0.000000 | 3.020053 | −1.212351 |
| 2 | $C_2$ | 0.000000 | 3.465015 | 0.116094 |
| 3 | $C_3$ | 0.000000 | 2.546574 | 1.174148 |
| 4 | $C_4$ | 0.000000 | 1.184470 | 0.887138 |
| 5 | $C_5$ | 0.000000 | 0.735227 | −0.451402 |
| 6 | $C_6$ | 0.000000 | 1.653346 | −1.506074 |
| 7 | $C_7$ | 0.000000 | 0.000000 | 1.832470 |
| 8 | $C_8$ | 0.000000 | −1.184470 | 0.887138 |
| 9 | $C_9$ | 0.000000 | −2.546574 | 1.174148 |
| 10 | $C_{10}$ | 0.000000 | −3.465015 | 0.116094 |
| 11 | $C_{11}$ | 0.000000 | −3.020053 | −1.212351 |
| 12 | $C_{12}$ | 0.000000 | −1.653346 | −1.506074 |
| 13 | $C_{13}$ | 0.000000 | −0.735227 | −0.451402 |
| 14 | $H_1$ | –0.881572 | 0.000000 | 2.488553 |
| 15 | $H_2$ | 0.000000 | 3.745412 | −2.022129 |
| 16 | $H_3$ | 0.000000 | 4.531400 | 0.327029 |
| 17 | $H_4$ | 0.000000 | 2.898928 | 2.203636 |
| 18 | $H_5$ | 0.000000 | 1.315793 | −2.539821 |
| 19 | $H_6$ | 0.881572 | 0.000000 | 2.488553 |
| 20 | $H_7$ | 0.000000 | −2.898928 | 2.203636 |
| 21 | $H_8$ | 0.000000 | −4.531400 | 0.327029 |
| 22 | $H_9$ | 0.000000 | −3.745412 | −2.022129 |
| 23 | $H_{10}$ | 0.000000 | −1.315793 | −2.539821 |

## Section S2. Calculated anharmonic vibrational frequencies

**Table S4.** Anharmonic vibrational frequencies ($cm^{-1}$) for acenaphthene calculated with B3LYP/N07D and B3LYP/cc-pVTZ at the VPT2 level of theory

| Symmetry | Mode | B3LYP/N07D | B3LYP/cc-pVTZ |
| --- | --- | --- | --- |
| $A_1$ | 1 | 3067 | 3060 |
| | 2 | 3055 | 3046 |
| | 3 | 3032 | 3025 |
| | 4 | 2942 | 2942 |
| | 5 | 1603 | 1600 |
| | 6 | 1601 | 1601 |
| | 7 | 1455 | 1457 |
| | 8 | 1437 | 1437 |
| | 9 | 1416 | 1420 |
| | 10 | 1367 | 1364 |
| | 11 | 1248 | 1252 |
| | 12 | 1216 | 1218 |
| | 13 | 1179 | 1181 |
| | 14 | 1047 | 1049 |
| | 15 | 994 | 997 |
| | 16 | 925 | 922 |
| | 17 | 803 | 809 |
| | 18 | 637 | 638 |
| | 19 | 546 | 550 |
| | 20 | 419 | 421 |
| $A_2$ | 21 | 2916 | 2905 |
| | 22 | 1206 | 1211 |
| | 23 | 1003 | 1015 |
| | 24 | 955 | 988 |
| | 25 | 869 | 891 |
| | 26 | 743 | 756 |
| | 27 | 615 | 637 |
| | 28 | 442 | 450 |
| | 29 | 231 | 230 |
| | 30 | 86 | 82 |
| $B_1$ | 31 | 2934 | 2924 |
| | 32 | 1137 | 1146 |
| | 33 | 963 | 999 |
| | 34 | 893 | 920 |
| | 35 | 844 | 870 |
| | 36 | 781 | 792 |
| | 37 | 758 | 769 |
| | 38 | 557 | 567 |
| | 39 | 466 | 473 |
| | 40 | 215 | 218 |
| | 41 | 160 | 165 |

| Symmetry | Mode | B3LYP/N07D | B3LYP/cc-pVTZ |
|---|---|---|---|
| $B_2$ | 42 | 3066 | 3061 |
| | 43 | 3054 | 3033 |
| | 44 | 3032 | 3008 |
| | 45 | 2935 | 2934 |
| | 46 | 1623 | 1614 |
| | 47 | 1504 | 1507 |
| | 48 | 1472 | 1475 |
| | 49 | 1429 | 1433 |
| | 50 | 1363 | 1360 |
| | 51 | 1278 | 1278 |
| | 52 | 1236 | 1224 |
| | 53 | 1210 | 1215 |
| | 54 | 1161 | 1161 |
| | 55 | 1092 | 1095 |
| | 56 | 1025 | 1028 |
| | 57 | 819 | 826 |
| | 58 | 661 | 665 |
| | 59 | 504 | 507 |
| | 60 | 453 | 453 |

**Table S5.** Anharmonic vibrational frequencies ($cm^{-1}$) for acenaphthylene calculated with B3LYP/N07D and B3LYP/cc-pVTZ at the VPT2 level of theory

| Symmetry | Mode | B3LYP/N07D | B3LYP/cc-pVTZ |
| --- | --- | --- | --- |
| $A_1$ | 1 | 3114 | 3102 |
| | 2 | 3073 | 3062 |
| | 3 | 3045 | 3036 |
| | 4 | 3042 | 3033 |
| | 5 | 1620 | 1618 |
| | 6 | 1602 | 1598 |
| | 7 | 1508 | 1508 |
| | 8 | 1431 | 1430 |
| | 9 | 1414 | 1414 |
| | 10 | 1359 | 1358 |
| | 11 | 1249 | 1252 |
| | 12 | 1186 | 1187 |
| | 13 | 1087 | 1088 |
| | 14 | 1039 | 1038 |
| | 15 | 1013 | 1014 |
| | 16 | 806 | 810 |
| | 17 | 660 | 660 |
| | 18 | 552 | 555 |
| | 19 | 418 | 417 |
| $A_2$ | 20 | 961 | 994 |
| | 21 | 913 | 934 |
| | 22 | 897 | 914 |
| | 23 | 753 | 765 |
| | 24 | 661 | 669 |
| | 25 | 574 | 577 |
| | 26 | 370 | 372 |
| | 27 | 211 | 209 |
| $B_1$ | 28 | 967 | 998 |
| | 29 | 911 | 933 |
| | 30 | 841 | 866 |
| | 31 | 773 | 783 |
| | 32 | 730 | 744 |
| | 33 | 607 | 613 |
| | 34 | 456 | 459 |
| | 35 | 227 | 226 |
| | 36 | 158 | 157 |
| $B_2$ | 37 | 3095 | 3078 |
| | 38 | 3064 | 3062 |
| | 39 | 3075 | 3069 |
| | 40 | 3042 | 3031 |
| | 41 | 1623 | 1617 |
| | 42 | 1484 | 1483 |
| | 43 | 1457 | 1455 |

| Symmetry | Mode | B3LYP/N07D | B3LYP/cc-pVTZ |
|---|---|---|---|
| | 44 | 1394 | 1391 |
| | 45 | 1310 | 1306 |
| | 46 | 1226 | 1229 |
| | 47 | 1201 | 1205 |
| | 48 | 1161 | 1159 |
| | 49 | 1093 | 1096 |
| | 50 | 1015 | 1016 |
| | 51 | 866 | 870 |
| | 52 | 686 | 687 |
| | 53 | 512 | 513 |
| | 54 | 466 | 465 |

**Table S6.** Anharmonic vibrational frequencies ($cm^{-1}$) for fluorene calculated with B3LYP/N07D and B3LYP/cc-pVTZ at the VPT2 level of theory

| Symmetry | Mode | B3LYP/N07D | B3LYP/cc-pVTZ |
| --- | --- | --- | --- |
| $A_1$ | 1 | 3068 | 3061 |
| | 2 | 3058 | 3081 |
| | 3 | 3073 | 3038 |
| | 4 | 3027 | 3013 |
| | 5 | 2913 | 2910 |
| | 6 | 1614 | 1613 |
| | 7 | 1582 | 1580 |
| | 8 | 1477 | 1483 |
| | 9 | 1450 | 1455 |
| | 10 | 1414 | 1402 |
| | 11 | 1354 | 1350 |
| | 12 | 1295 | 1298 |
| | 13 | 1233 | 1226 |
| | 14 | 1186 | 1191 |
| | 15 | 1165 | 1165 |
| | 16 | 1095 | 1101 |
| | 17 | 1027 | 1031 |
| | 18 | 843 | 845 |
| | 19 | 745 | 748 |
| | 20 | 635 | 639 |
| | 21 | 416 | 415 |
| | 22 | 212 | 215 |
| $A_2$ | 23 | 1134 | 1130 |
| | 24 | 967 | 1024 |
| | 25 | 932 | 966 |
| | 26 | 862 | 870 |
| | 27 | 782 | 800 |
| | 28 | 723 | 731 |
| | 29 | 566 | 581 |
| | 30 | 430 | 435 |
| | 31 | 272 | 272 |
| | 32 | 133 | 129 |
| $B_1$ | 33 | 2908 | 2905 |
| | 34 | 969 | 1018 |
| | 35 | 958 | 959 |
| | 36 | 911 | 931 |
| | 37 | 851 | 864 |
| | 38 | 739 | 771 |
| | 39 | 696 | 705 |
| | 40 | 475 | 482 |
| | 41 | 414 | 421 |
| | 42 | 240 | 250 |
| | 43 | 96 | 100 |

| Symmetry | Mode | B3LYP/N07D | B3LYP/cc-pVTZ |
|---|---|---|---|
| $B_2$ | 44 | 3068 | 3062 |
| | 45 | 3071 | 3080 |
| | 46 | 3059 | 3038 |
| | 47 | 3028 | 3012 |
| | 48 | 1615 | 1616 |
| | 49 | 1589 | 1584 |
| | 50 | 1481 | 1483 |
| | 51 | 1455 | 1464 |
| | 52 | 1319 | 1315 |
| | 53 | 1306 | 1303 |
| | 54 | 1193 | 1196 |
| | 55 | 1172 | 1174 |
| | 56 | 1158 | 1155 |
| | 57 | 1110 | 1116 |
| | 58 | 1032 | 1038 |
| | 59 | 1006 | 1013 |
| | 60 | 801 | 802 |
| | 61 | 628 | 632 |
| | 62 | 545 | 548 |
| | 63 | 491 | 496 |

# Section S3. Mode displacements of assigned vibrational modes

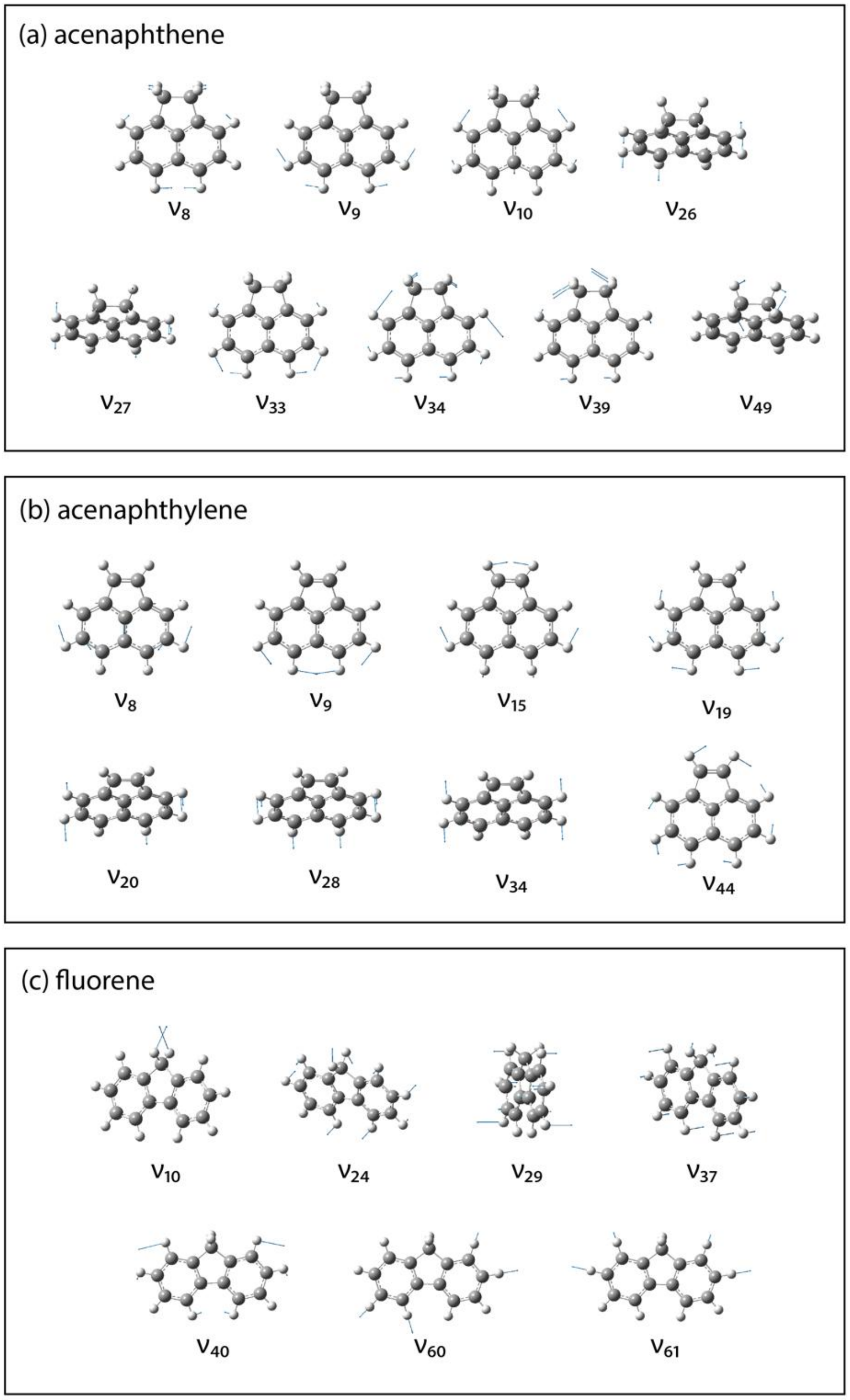

**Fig. S1.** Displacements for each vibrational mode of (a) acenaphthene, (b) acenaphthylene, and (c) fluorene assigned in Table 1 of the main text. Displacements are calculated with B3LYP/N07D and rendered in GaussView (1).

# Section S4. Zoomed-in views of rovibrational structure

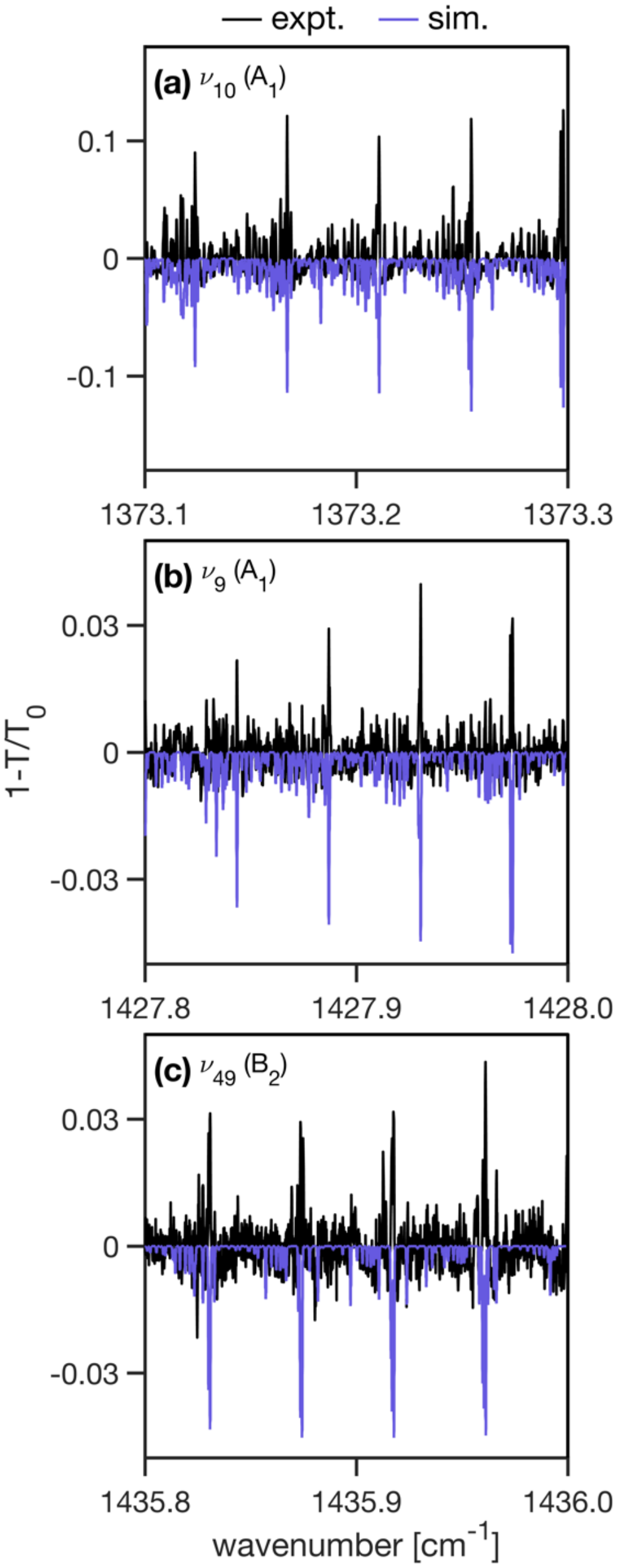

**Fig. S2.** Zoomed-in views of the rovibrational spectra of acenaphthene plotted in Fig. 3 of the main text: (a) R branch transitions in the $\nu_{10}$ band near 1373.2 $cm^{-1}$, (b) R branch transitions in the $\nu_9$ band near 1427.9 $cm^{-1}$, and (c) R branch transitions in the $\nu_{49}$ band near 1435.9 $cm^{-1}$. Experimental CE-FCS spectra are plotted as black traces, while rovibrational simulations performed in PGOPHER are plotted in inverted purple traces.

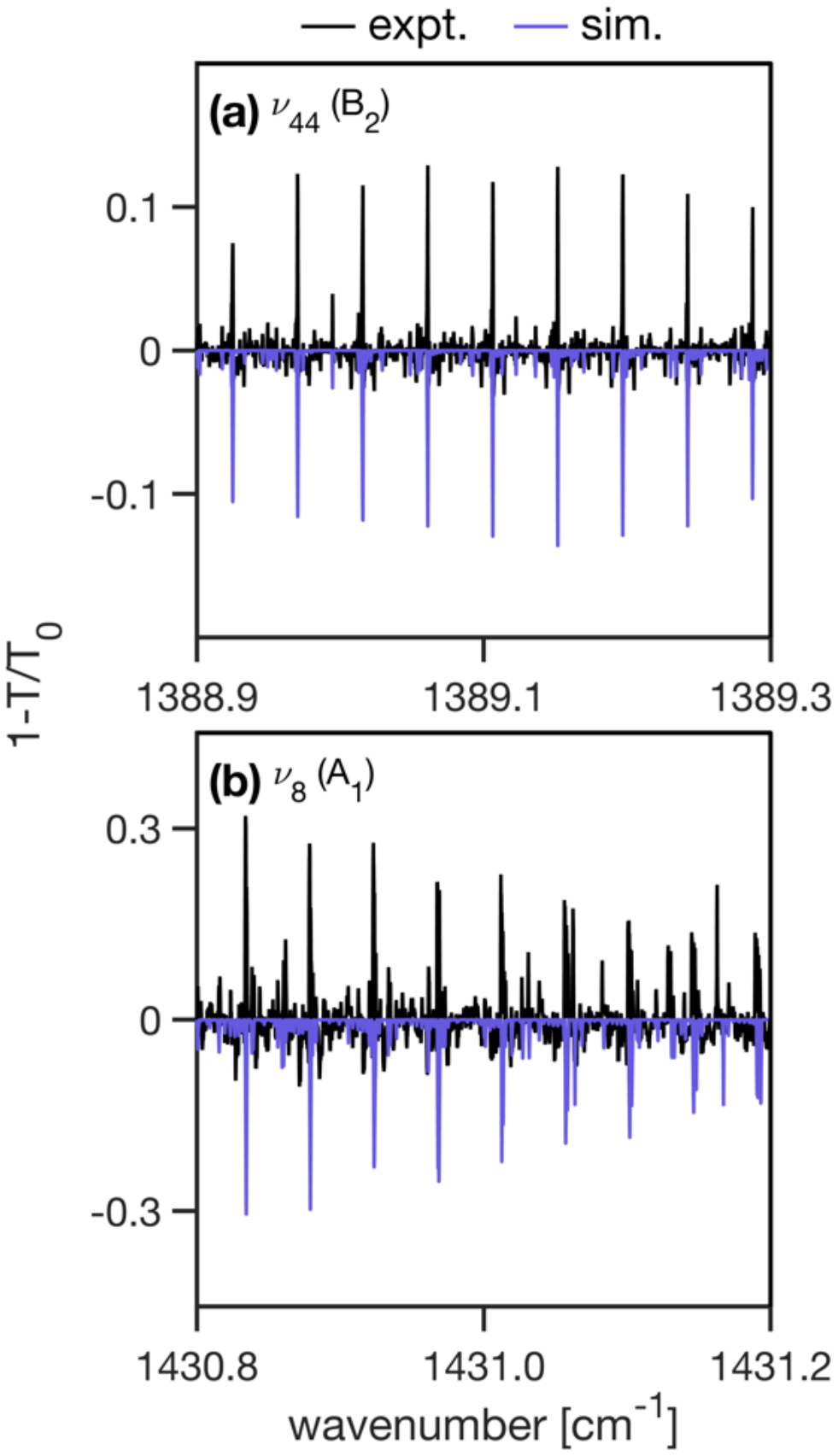

**Fig. S3.** Zoomed-in views of the rovibrational spectra of acenaphthylene plotted in Fig. 4 of the main text: (a) P branch transitions in the $\nu_{44}$ band near 1389.1 $cm^{-1}$ and (b) R branch transitions in the $\nu_8$ band near 1431 $cm^{-1}$. Experimental CE-FCS spectra are plotted as black traces, while rovibrational simulations performed in PGOPHER are plotted in inverted purple traces.

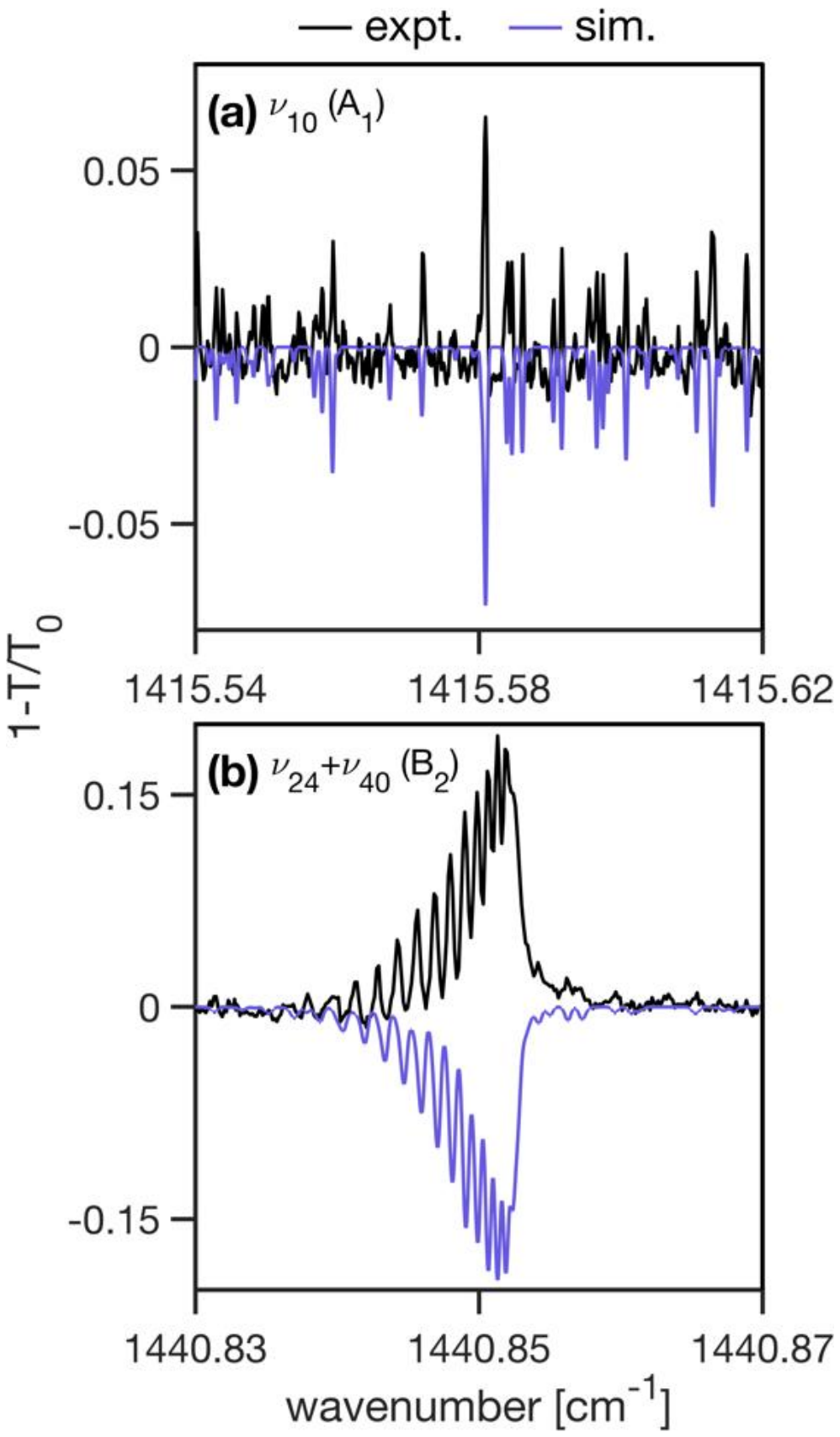

**Fig. S4.** Zoomed-in views of the rovibrational spectra of fluorene plotted in Fig. 5 of the main text: (a) R branch transitions in the $\nu_{10}$ band near 1415.58 $cm^{-1}$ and (b) the central Q branch of the $\nu_{24} + \nu_{40}$ band near 1440.85 $cm^{-1}$. Experimental CE-FCS spectra are plotted as black traces, while rovibrational simulations performed in PGOPHER are plotted in inverted purple traces.

## Section S5. Simulating cavity-enhanced absorption spectra

We analyze our experimental spectra by comparison to rovibrational simulations generated using the PGOPHER software package (2), as described in the main text. The simulated spectra plotted in Figs. 3–5 of the main text and Figs. S2–S4 of the SI represent the PGOPHER absorption cross section output processed to account for absolute cavity-enhanced absorption, in order to better permit direct comparison to experimental data.

To simulate cavity-enhanced absorption, we assume that every frequency comb tooth is perfectly coupled into a resonant cavity mode, neglecting any intracavity dispersion. This assumption allows us to use the following equation for the fraction of incident light absorbed by the intracavity medium (3):

$$A(\nu) = 1 - \frac{T^2 e^{-\sigma(\nu)NL}}{\left[1 - R e^{-\sigma(\nu)NL}\right]^2} \tag{S1}$$

where $T$ and $R$ are the transmission and reflectivity intensity coefficients of each cavity mirror, taken, respectively, to be $2.4 \times 10^{-4}$ and 0.99976 for the 7.0 µm spectral window, and $4 \times 10^{-4}$ and 0.9996 for the 7.2 µm spectral window; $\sigma(\nu)$ is the frequency-dependent absorption cross section of the intracavity molecules; $N$ is the number density of the intracavity molecules; and $L$ is the 8 cm pathlength through the cryogenic buffer gas cell.

Since $\sigma(\nu)$ is not known on an absolute scale for these bands and we have only a rough experimental estimate of $N$, we use the following procedure to evaluate Eq. S1. We use dispersive lineshape fits of individual rovibrational transitions in the experimental data (see Section S7 below) to extract the $\sigma(\nu) \cdot N \cdot L$ product for 5–25 transitions in each vibrational band of each molecule. We estimate $\sigma(\nu)$ by scaling the frequency-dependent absorption cross section simulated in PGOPHER by the integrated band intensity predicted by B3LYP/cc-pVTZ. In combination with this estimate for $\sigma(\nu)$ and our known pathlength $L$, the fitted $\sigma(\nu) \cdot N \cdot L$ then allows us to recover the intracavity molecular number density $N$ for each experiment and confirm that it falls on the expected order of $10^{11}$ $cm^{-3}$. We finally substitute the fitted $\sigma(\nu) \cdot N \cdot L$ product for each band into Eq. S1, then adjust $\sigma(\nu) \cdot N \cdot L$ such that the resulting simulated cavity-enhanced absorption spectrum visually matches the absolute absorption intensity of the experimental trace for each band.

# Section S6. Calculated excited-state rotational constants

**Table S7.** Excited-state rotational constants (MHz) for the vibrational bands of acenaphthene plotted in Fig. 3 of the main text, calculated with B3LYP/N07D and B3LYP/cc-pVTZ at the VPT2 level of theory

| | B3LYP/N07D | | | B3LYP/cc-pVTZ | | |
|---|---|---|---|---|---|---|
| Vib. mode | $A'$ | $B'$ | $C'$ | $A'$ | $B'$ | $C'$ |
| $\nu_{26} + \nu_{27}$ | 1394.18 | 1180.97 | 645.36 | 1405.85 | 1192.18 | 651.18 |
| $\nu_{34} + \nu_{39}$ | 1395.20 | 1181.03 | 645.42 | 1407.05 | 1192.21 | 651.24 |
| $\nu_{10}$ | 1395.02 | 1180.52 | 644.70 | 1406.66 | 1191.68 | 650.49 |
| $\nu_{9}$ | 1395.08 | 1181.12 | 644.94 | 1406.84 | 1191.94 | 650.73 |
| $\nu_{49}$ | 1395.83 | 1181.36 | 645.36 | 1407.65 | 1192.54 | 651.15 |

**Table S8.** Excited-state rotational constants (MHz) for the vibrational bands of acenaphthylene plotted in Fig. 4 of the main text, calculated with B3LYP/N07D and B3LYP/cc-pVTZ at the VPT2 level of theory

| | B3LYP/N07D | | | B3LYP/cc-pVTZ | | |
|---|---|---|---|---|---|---|
| Vib. mode | $A'$ | $B'$ | $C'$ | $A'$ | $B'$ | $C'$ |
| $\nu_{44}$ | 1496.83 | 1208.07 | 668.54 | 1510.02 | 1219.80 | 674.77 |
| $\nu_{9}$ | 1497.37 | 1208.40 | 668.84 | 1510.41 | 1219.56 | 674.80 |
| $\nu_{8}$ | 1496.23 | 1207.41 | 668.42 | 1509.84 | 1219.53 | 674.86 |

**Table S9.** Excited-state rotational constants (MHz) for the vibrational bands of fluorene plotted in Fig. 5 of the main text, calculated with B3LYP/N07D and B3LYP/cc-pVTZ at the VPT2 level of theory

| | B3LYP/N07D | | | B3LYP/cc-pVTZ | | |
|---|---|---|---|---|---|---|
| Vib. mode | $A'$ | $B'$ | $C'$ | $A'$ | $B'$ | $C'$ |
| $\nu_{10}$ | 2157.73 | 579.71 | 458.44 | 2178.35 | 584.81 | 462.52 |
| $\nu_{24} + \nu_{40}$ | 2156.50 | 579.59 | 458.47 | 2177.03 | 584.68 | 462.56 |

# Section S7. Dispersive lineshape fitting

The presence of absorbing intracavity molecules slightly shifts the cavity mode frequencies, which in turn impacts transmission of comb light through the cavity and imparts dispersive lineshapes onto the observed molecular absorption features. We fit these asymmetric lineshapes using the dispersion-adjusted Gaussian lineshape model described by Foltynowicz *et al.* (4). Figure S5 presents a dispersive lineshape fit for a representative rovibrational transition of each molecule considered herein.

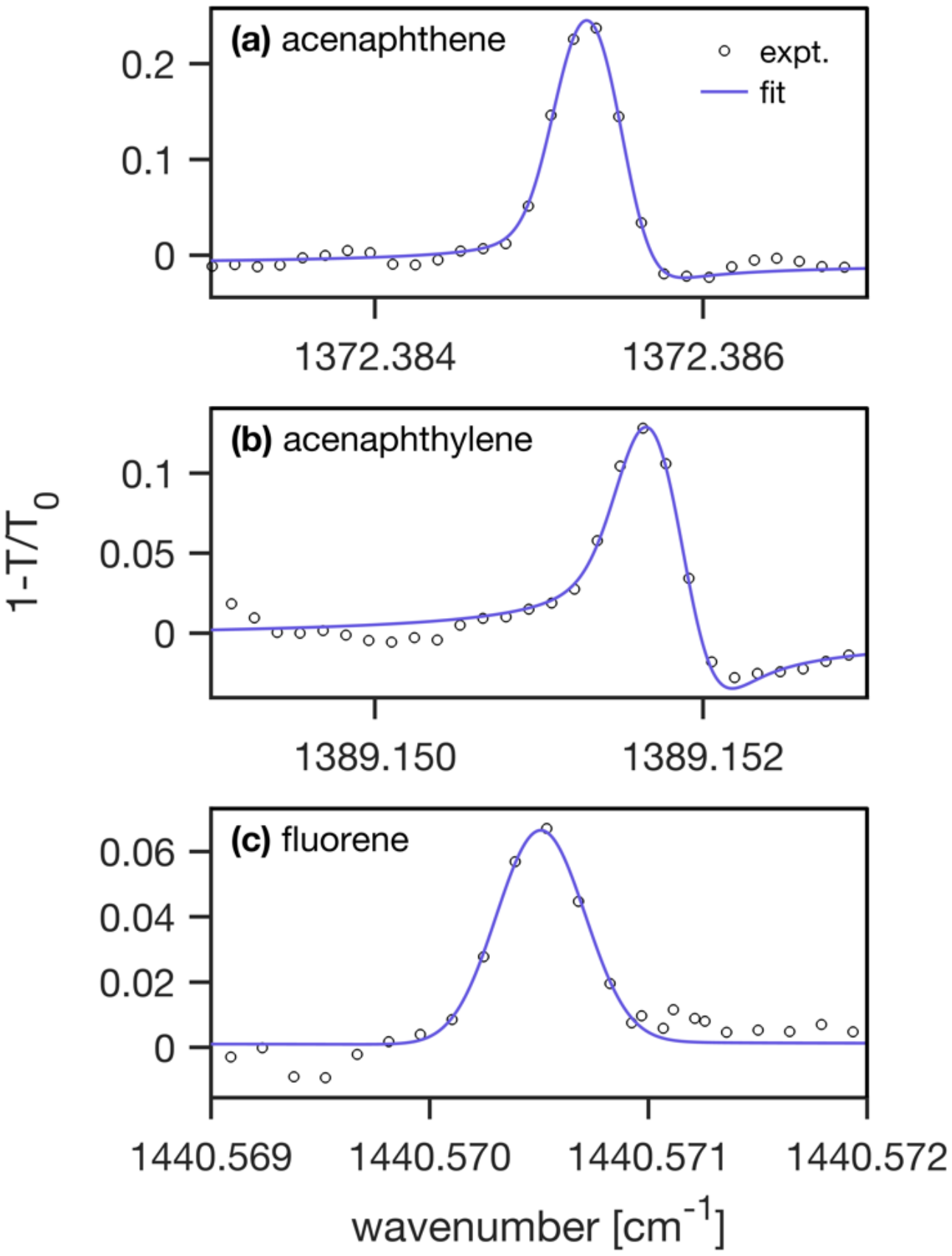

**Fig. S5.** Representative dispersive lineshape fits for (a) a P branch transition in the $\nu_{10}$ band of acenaphthene, (b) a P branch transition in the $\nu_{44}$ band of acenaphthylene, and (c) a P branch transition in the $\nu_{24} + \nu_{40}$ band of fluorene.

## Section S8. Molecular translational temperatures

To find the translational temperature of each molecule, we fit the absorption profile of individual rovibrational lines with a dispersive lineshape (see Section S7 and Ref. (5) for further details). Since pressure broadening is negligible under our experimental conditions, we ascribe the resulting intrinsic molecular linewidths entirely to Doppler broadening, which then allows us to extract the translational temperature of each rovibrational line. For each band, we average the linewidths of 5–25 well-fitted rovibrational transitions. We report the translational temperature for each molecule averaged across all bands in Table S10. The observed translational temperatures increase slightly with the temperature of the oven source used for each PAH.

**Table S10.** Oven temperatures and derived translational temperatures

| molecule | oven temperature (°C) | translational temperature (K) |
| --- | --- | --- |
| acenaphthene | 68 | 27.5 |
| acenaphthylene | 72 | 29.5 |
| fluorene | 80 | 30.5 |

## Section S9. Weak and obscured rovibrational bands

We observe several additional rovibrational bands of acenaphthene, acenaphthylene, and fluorene that we are unable to fit due to weak intensity or obstruction of the band by atmospheric water absorption. These bands are plotted below in Figs. S6–S8 and listed in Table 1 of the main text, though band centers are estimated and are therefore reported only to the nearest 0.1 $cm^{-1}$.

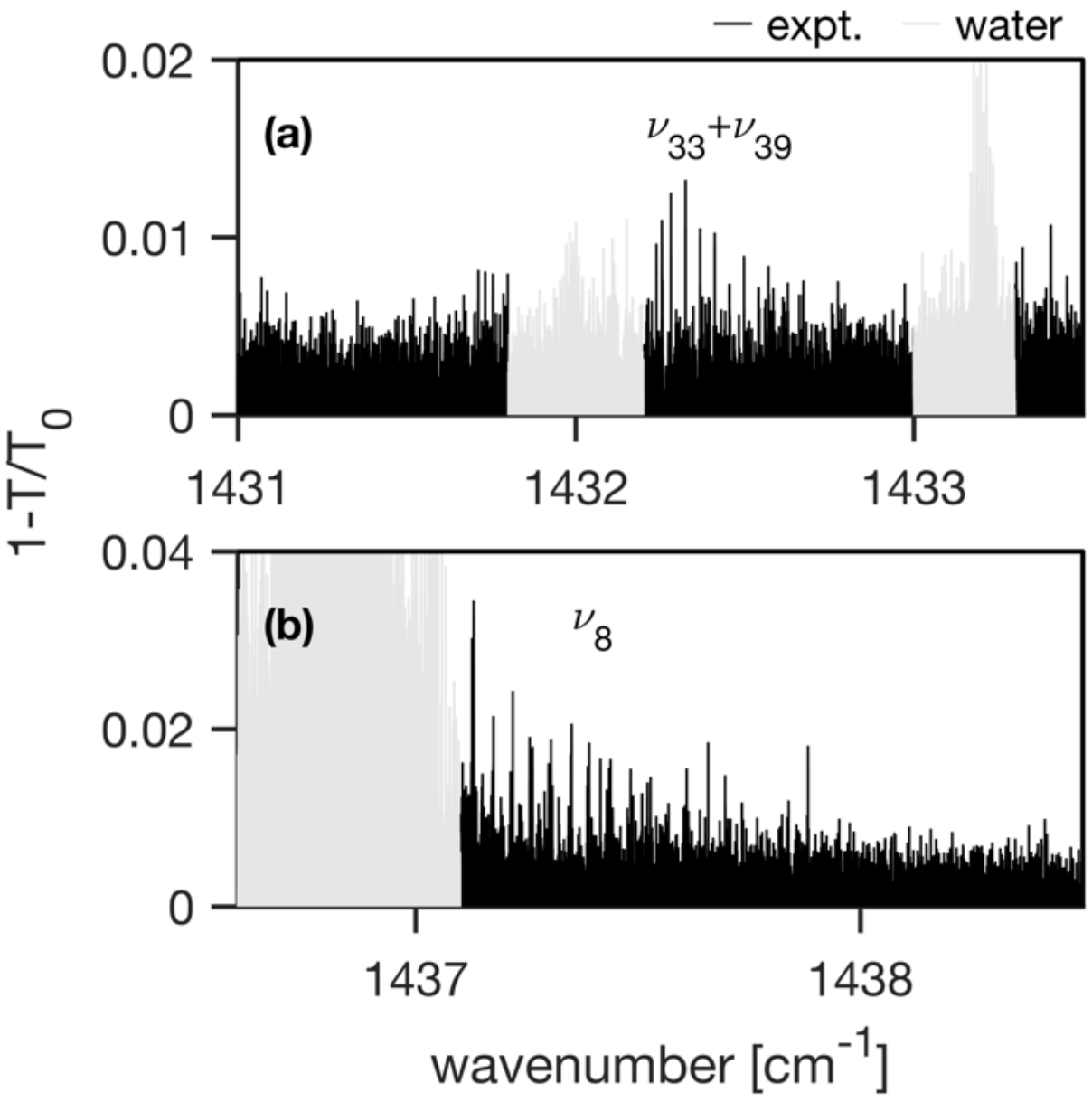

**Fig. S6.** Weak rovibrational bands observed for acenaphthene: (a) the combination band $\nu_{33} + \nu_{39}$ ($A_1$ sym.) and (b) the R branch of the $\nu_8$ fundamental band ($A_1$ sym.). Grayed-out regions are somewhat obscured by atmospheric water absorption.

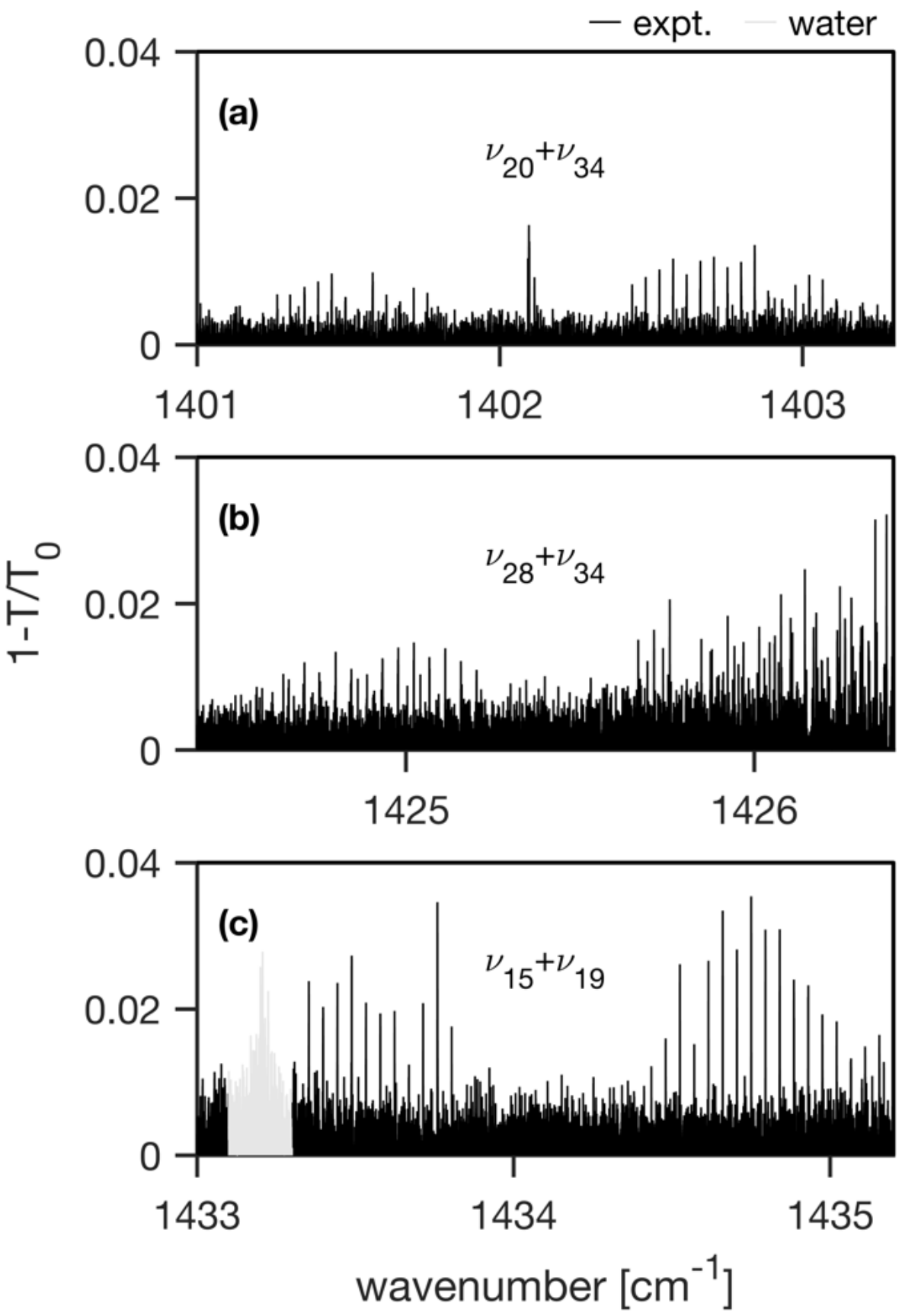

**Fig. S7.** Weak combination bands observed for acenaphthylene: (a) $\nu_{20} + \nu_{34}$ ($B_2$ sym.), (b) $\nu_{28} + \nu_{34}$ ($A_1$ sym.), and (c) $\nu_{15} + \nu_{19}$ ($A_1$ sym.). Grayed-out regions are somewhat obscured by atmospheric water absorption.

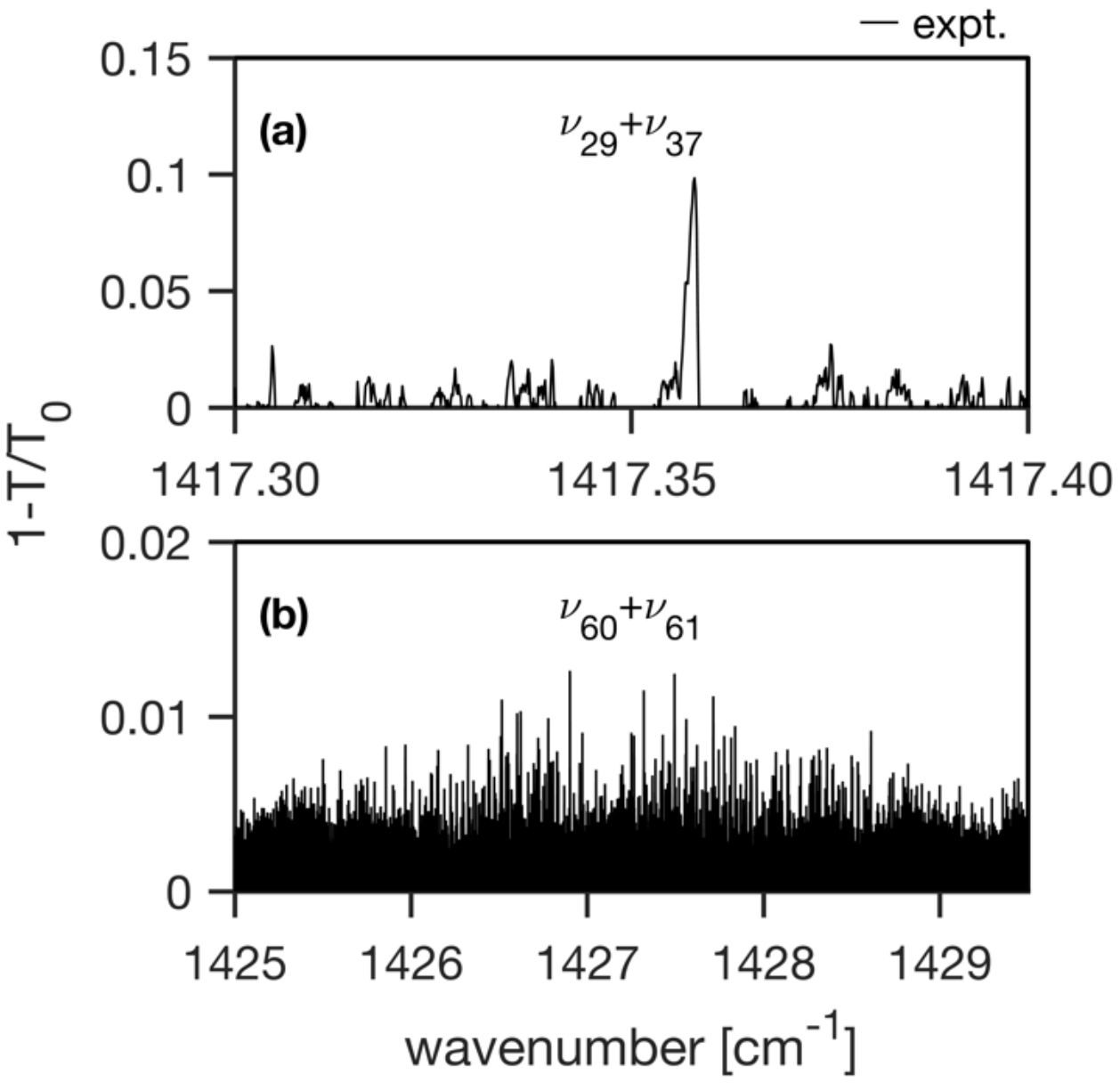

**Fig. S8.** Weak combination bands of fluorene: (a) the central Q branch of $\nu_{29} + \nu_{37}$ ($B_2$ sym.) and (b) $\nu_{60} + \nu_{61}$ ($A_1$ sym.).

# Supplementary References